%% file: paper-v1.tex
\documentclass[journal]{IEEEtran}
\usepackage[super]{nth}
\usepackage{hyperref}
\usepackage{cite}
\usepackage[pdftex]{graphicx}
\usepackage{subcaption}
\usepackage{float}
\usepackage{balance}

\usepackage{xspace}

\usepackage{amsmath}
\usepackage{amssymb}
\usepackage{tabularx}
\usepackage{makecell}
\newcolumntype{C}[1]{>{\centering\arraybackslash}p{#1}}
\newcolumntype{Y}{>{\centering\arraybackslash}X}

\usepackage{booktabs}
\usepackage{multirow}
\usepackage[table]{xcolor}
\usepackage{pifont}

\usepackage{amsmath}
\usepackage{enumitem}

\usepackage{algorithm}
\usepackage{algpseudocode}
\usepackage{comment}
\usepackage{mathtools}

\usepackage{tcolorbox}

\usepackage{svg}
\graphicspath{ {./images/} }

\usepackage{acronym}
    \acrodef{ML}{Machine Learning}
    \acrodef{CL}{Continual Learning}
    \acrodef{FL}{Federated Learning}
    \acrodef{FCL}{Federated Continual Learning}
    \acrodef{PFL}{Personalized Federated Learning}
    \acrodef{non-IID}{non-independent and identically distributed}
    \acrodef{MoE}{Mixture-of-Experts}

\newcommand{\method}{\texttt{AgentBridge}\xspace}

\definecolor{commentgreen}{RGB}{0,128,0}
\newcommand{\algcomment}[1]{%
    \textcolor{commentgreen}{\textit{// #1}}}
    
\tcbset{
    takeawaystyle/.style={
        sharp corners,
        colback=white,
        before skip=3pt,
        after skip=3pt
    }
}

\newtcolorbox{boxH}{
    takeawaystyle,
    colback=gray!8,
    colframe=black!60,
    boxrule=0.5pt,
    leftrule=3pt,
    left=1pt,
    right=1pt,
    top=1pt,
    bottom=1pt
}

\begin{document}

\title{\method: Efficient State Synchronization in Cloud–Edge Agent Systems}
\author{%
\begin{tabular}{@{}c@{}}
Di~Wu\IEEEauthorrefmark{1},
Yining~Jia\IEEEauthorrefmark{1},
Jiawei~Luo\IEEEauthorrefmark{2},
Yizhou~Han\IEEEauthorrefmark{2},
Yijun~Shen\IEEEauthorrefmark{1},
Zheming~Wang\IEEEauthorrefmark{1},
and Bo~Chen\IEEEauthorrefmark{1}\\[2pt]
\IEEEauthorrefmark{1}\textit{Zhejiang University of Technology, China}
\qquad
\IEEEauthorrefmark{2}\textit{ University of St Andrews, UK}
\end{tabular}%
\thanks{Corresponding author: Yijun Shen (E-mail: shenyiiun0921@163.com).}%
\thanks{Di Wu, Yining Jia, Yijun Shen, Zheming Wang, and Bo Chen are
with Zhejiang University of Technology, China.}%
\thanks{Jiawei Luo and Yizhou Han are with the School of Computer
Science, University of St Andrews, UK.}%
\thanks{Copyright \copyright~20xx IEEE. Personal use of this material
is permitted. However, permission to use this material for any other
purposes must be obtained from the IEEE by sending a request to
pubs-permissions@ieee.org.}%
}

\maketitle
\thispagestyle{plain}
\pagestyle{plain}

\begin{abstract}
\input{sections/abstract}
\end{abstract}


\IEEEpeerreviewmaketitle

\section{Introduction}
\label{sec:introduction}
\input{sections/introduction}

\section{Background}
\label{sec:Background}
\input{sections/background}

\section{Motivation}
\label{sec:motivation}
\input{sections/motivation}

\section{\method}
\label{sec:method}
\input{sections/method}

\section{Evaluation}
\label{sec:evaluation}
\input{sections/evaluation}


\section{Related Work}
\label{sec:relatedwork}
\input{sections/relatedwork}

\section{Conclusions}
\label{sec:conclusion}

\input{sections/conclusion}


\balance
\bibliographystyle{IEEEtran}
\bibliography{references}

\input{sections/authorsbiography}

\appendices
\input{sections/appendix}

\end{document}

%% file: sections/abstract.tex
Cloud--edge agent systems rely on information exchange to coordinate task execution. However, existing approaches often fail to provide agents with the information they need when making decisions, leading to ineffective task delegation and delayed intervention. In this paper, we propose \method, a state synchronization layer that dynamically determines what information to synchronize between cloud and edge agents and when to synchronize it. By integrating state representation with event-driven execution control, \method enables informed task delegation and timely intervention during execution. Our evaluation on 60 tasks across two execution modes demonstrates that \method improves task success rates by up to 22.8\% and reduces average task completion time by up to 50.8\% compared with existing baselines.


%% file: sections/introduction.tex
Cloud--edge agent systems have emerged to address complex tasks that require both advanced reasoning capabilities and interactions with local environments~\cite{huang2026empowering,liu2026aims,shao2025division,wu2026agentic,qiu2026cloudless}. In these systems, cloud agents leverage powerful large language models (LLMs) for reasoning and planning, while edge agents interact directly with local tools, terminal, and data~\cite{agrawal2026llm,lee2024mobilegpt}. During task execution, cloud agents rely on execution feedback from edge agents to refine their plans, while edge agents rely on cloud guidance to determine their subsequent actions~\cite{jiang2026openphone}. This interdependence makes effective communication and coordination essential for successful task completion.

\begin{figure}[t]
    \centering
    \includegraphics[width=\columnwidth]{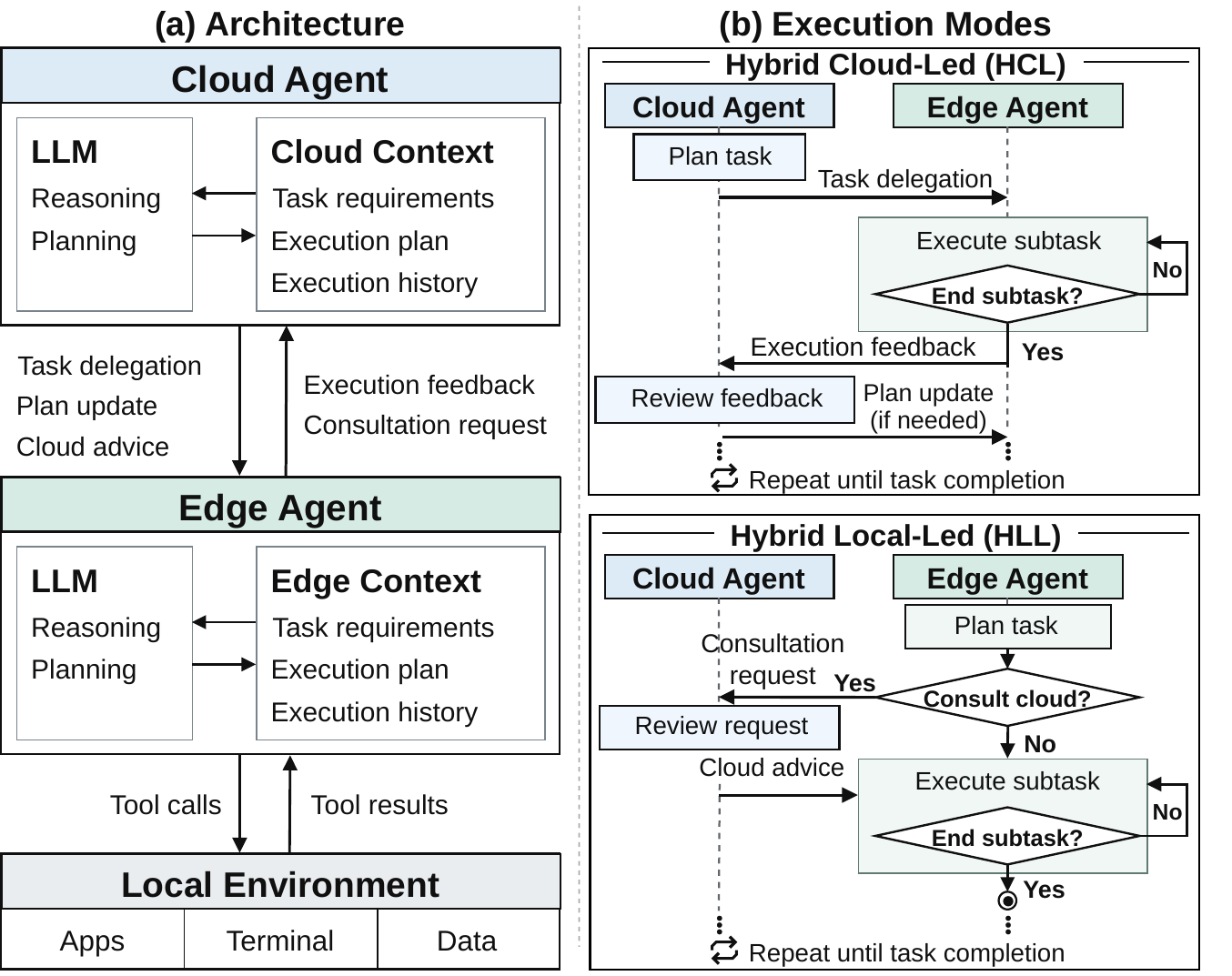}
    \caption{Overview of cloud--edge agent systems. (a) Shared architecture. (b) Execution workflows in Hybrid Cloud-Led (HCL) and Hybrid Local-Led (HLL) modes.}
    \label{fig:cloud-edge-architecture}
\end{figure}

Fig.~\ref{fig:cloud-edge-architecture}(a) illustrates the shared architecture of cloud--edge agent systems~\cite{CORE}. Each agent maintains its own execution context, including task requirements, execution plans, and execution history, which the LLM uses for reasoning and planning. The cloud agent delegates tasks, updates execution plans, or provides advice, while the edge agent interacts with the local environment through tool calls and returns execution feedback or requests cloud assistance. Both agents incorporate the information received from each other into their respective execution contexts. Consequently, each agent's decisions depend on both its local execution history and the information received from the other agent~\cite{AutoGen}.

However, we find that in existing cloud--edge agent systems, agents often make decisions based on incomplete or outdated information about each other, leading to longer task completion times and lower task success rates. The information required for effective decision-making includes both execution capabilities (e.g., model reasoning capabilities, available tools, and hardware resources) and runtime states (e.g., resource utilization, task progress, intermediate results, and execution plans). Specifically, our analysis of execution traces (Section~\ref{sec:motivation}) shows that (i) cloud agents may delegate subtasks beyond the capabilities of edge agents, resulting in repeated execution failures, and (ii) incomplete or delayed execution feedback prevents cloud agents from promptly detecting failures and revising their plans. These findings highlight the need for timely synchronization of decision-relevant information between cloud and edge agents.

Existing approaches do not fully address the information synchronization requirements of cloud--edge agent systems. For example, AdecPilot~\cite{AdecPilot} delegates planning and failure recovery to edge agents, which may repeatedly fail when subtasks exceed their capabilities. EcoAgent~\cite{EcoAgent} summarizes execution feedback to reduce communication overhead but may omit critical details needed to diagnose failures. PEVR and EVA~\cite{HybridMAS} rely on periodic cloud supervision, which may delay intervention when failures occur between consecutive reviews. Existing approaches lack a systematic mechanism for aligning information synchronization with the decision-making requirements of cloud and edge agents. This leaves a fundamental research question largely unanswered: \textbf{How can cloud--edge agent systems determine what information to synchronize and when to synchronize it to support effective decision-making?}

To address this question, we propose \method, a state synchronization layer for cloud--edge agent systems. In \method, the state captures decision-relevant information about cloud and edge agents at a given time. \method incorporates two modules. The \textit{agent state representation module} combines predefined state collection with agent-driven state generation to capture decision-relevant information across tasks and execution progress. The \textit{state synchronization and execution control module} integrates event-driven execution control with incremental state synchronization to deliver state updates when needed while minimizing redundant communication. Together, these modules enable cloud and edge agents to make informed decisions and coordinate task execution.  Our evaluation on 60 tasks across two cloud--edge execution modes demonstrates that \method improves task success rates by up to 22.8\% and reduces average task completion time by up to 50.8\% compared with baselines.

The main contributions of this paper are as follows:
\begin{itemize}
    \item We systematically investigate the impact of information synchronization on cloud--edge agent collaboration and identify how incomplete or outdated information undermines task delegation and execution coordination.

    \item We propose and implement \method, a state synchronization framework for cloud--edge agent systems that addresses two fundamental questions: what information to synchronize and when to synchronize it. \method supports different collaboration modes and enables timely intervention during task execution.
\end{itemize}

%% file: sections/background.tex
\textbf{Cloud--Edge Agent Execution Modes.}
Fig.~\ref{fig:cloud-edge-architecture}(b) illustrates two representative execution modes in cloud--edge agent systems~\cite{han2026agbench}, which we refer to as \textit{Hybrid Cloud-Led (HCL)} and \textit{Hybrid Local-Led (HLL)}. In both modes, a task is decomposed into a sequence of subtasks, each of which may involve multiple rounds of LLM inference and tool calls. The two modes differ primarily in which agent plans the subtasks and coordinates their execution.

\textbf{Hybrid Cloud-Led Execution.}
The cloud agent plans the task and delegates one subtask at a time to the edge agent, specifying the subtask requirements and relevant plan details. The edge agent independently executes the delegated subtask and returns execution feedback only when the subtask ends. The cloud agent then evaluates the feedback and revises the execution plan if necessary.

\textbf{Hybrid Local-Led Execution.}
The edge agent plans and executes subtasks and determines whether to seek cloud assistance before each subtask. When assistance is needed, the edge agent sends a consultation request containing the task requirements and relevant execution details to the cloud agent. The cloud agent provides advice, which the edge agent incorporates into its execution context to guide subsequent actions.

In both modes, collaboration depends on what information is exchanged between cloud and edge agents and when it is exchanged. In the following section, we investigate how these factors affect task success rates and completion time.

%% file: sections/motivation.tex
In this section, we investigate how insufficient information exchange between cloud and edge agents affects task execution. We analyze execution traces from 60 tasks across eight categories in AgBench~\cite{han2026agbench}, a benchmark suite for evaluating cloud--edge agent systems. Our analysis focuses on two aspects: (i) whether cloud agents have sufficient knowledge of edge capabilities and available resources for subtask delegation, and (ii) whether they receive sufficient and timely execution feedback for subsequent decisions.


\subsection{Insufficient Awareness of Edge Capabilities and Resources}
\label{sec:motivation_delegation}
Cloud agents may delegate subtasks that exceed the execution capabilities or resource limits of edge agents. This can occur when cloud agents lack sufficient information about edge execution capabilities and current resource conditions.

\begin{figure}[!t]
    \centering
    \includegraphics[width=\columnwidth]
        {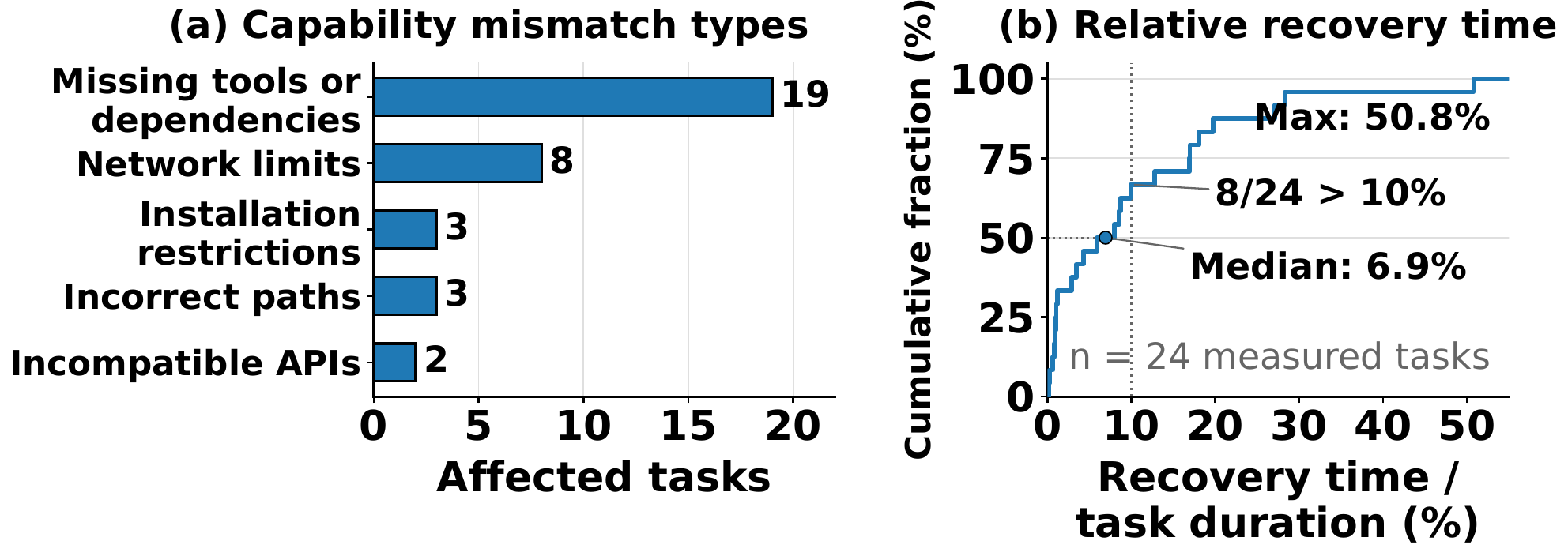}
   \caption{Impact of execution capability mismatches in HCL mode. (a) Number of tasks affected by each type of mismatch. (b) Cumulative distribution of recovery time as a percentage of task completion time across the 24 affected tasks.}
    \label{fig:mot_p1}
\end{figure}

\textbf{Execution Capability Mismatch.}
We execute all 60 tasks from AgBench~\cite{han2026agbench} in HCL mode, resulting in 282 subtask delegations, of which 36 (12.8\%) involve capability mismatches. These mismatches affect 24 of the 60 tasks (40.0\%) and result in 48 blocked tool calls. Fig.~\ref{fig:mot_p1}(a) shows the number of tasks affected by each type of mismatch. Missing tools or software dependencies are the most common, affecting 19 tasks, followed by network access restrictions in eight tasks. Other causes include installation restrictions, incorrect file paths, and API incompatibilities. A single task may involve multiple types of mismatches.

To quantify the impact of capability mismatches on task completion time, we measure the recovery time for each affected task. We define recovery time as the interval between the first blocked tool call and the first tool response indicating progress on the blocked operation. For example, when a required tool is unavailable, recovery ends when an alternative tool successfully performs the same operation. Fig.~\ref{fig:mot_p1}(b) shows that recovery accounts for more than 6.9\% of task completion time in half of the affected tasks (12/24). This proportion exceeds 10\% in one-third of the affected tasks (8/24) and reaches 50.8\% in the worst case. Without sufficient knowledge of edge capabilities, cloud agents may delegate infeasible subtasks, leading to unnecessary failures and recovery overhead.

\begin{figure}[!t]
    \centering
    \includegraphics[width=\columnwidth]
        {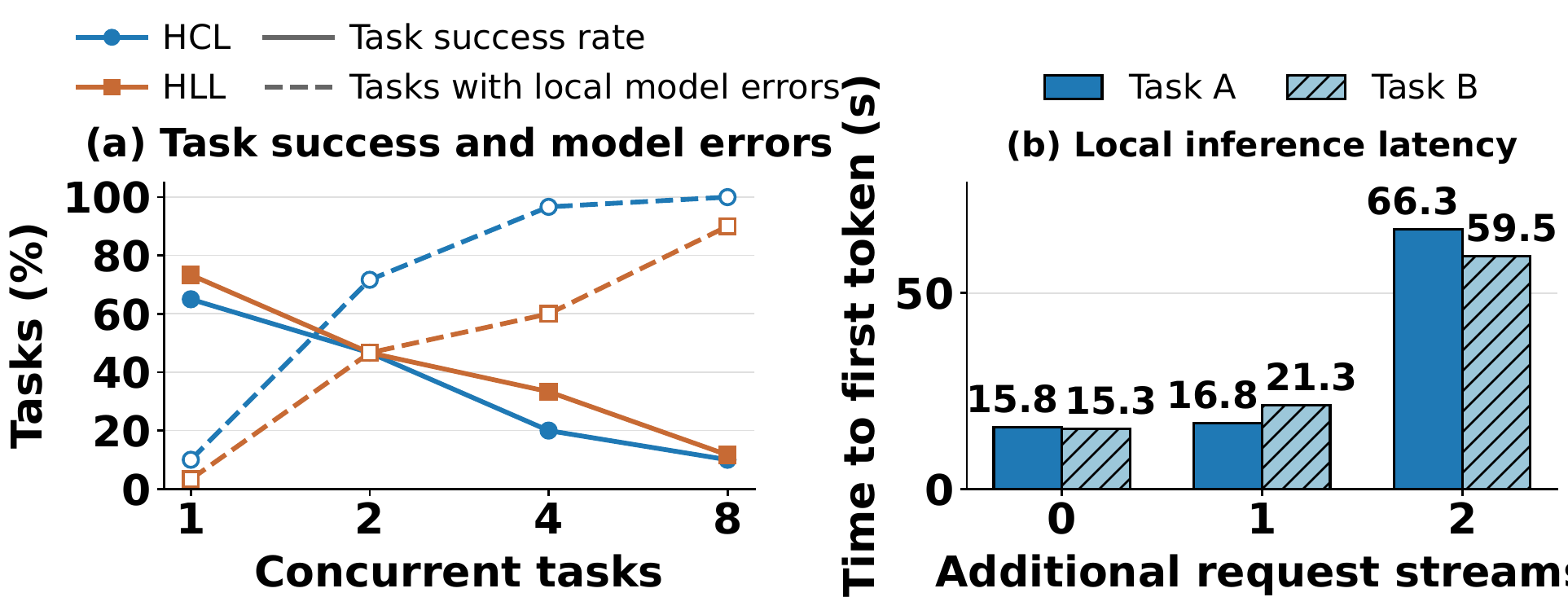}
    \caption{Impact of resource contention at the edge. (a) Task success rates and proportions of tasks experiencing inference errors under different levels of concurrency in HCL and HLL. (b) Time to first token (TTFT) for two representative tasks with different numbers of background inference request streams.}
    \label{fig:mot_p4}
\end{figure}

\textbf{Resource Contention.}
The availability of resources at the edge varies as concurrent tasks compete for shared resources. To examine the impact of resource contention, we execute the same 60 AgBench tasks under both HCL and HLL with 1, 2, 4, and 8 concurrent tasks. Fig.~\ref{fig:mot_p4}(a) shows that increasing the number of concurrent tasks from 1 to 8 raises the proportion of tasks experiencing edge inference errors from 10.0\% to 100\% in HCL and from 3.3\% to 90.0\% in HLL. Meanwhile, task success rates drop from 65.0\% to 10.0\% in HCL and from 73.3\% to 11.7\% in HLL.

We further investigate the impact of resource contention on edge inference latency using two representative tasks from AgBench (Tasks A and B). We execute each task separately on an edge inference service supporting up to two concurrent requests and introduce 0, 1, or 2 background inference request streams. Fig.~\ref{fig:mot_p4}(b) shows the time to first token (TTFT) of the first edge inference request for each task. Adding a second background request stream increases TTFT from 16.8 to 66.3 seconds for Task A and from 21.3 to 59.5 seconds for Task B, as requests exceeding the service capacity incur additional queuing delays. Without timely updates on edge resource availability, cloud agents may fail to adjust execution plans to mitigate resource contention.

\begin{boxH}
\textbf{Observation 1:}
\textit{Cloud and edge agents need to synchronize execution capabilities and resource availability to avoid infeasible subtask delegation and adapt to changing resource conditions.}
\end{boxH}

\subsection{Insufficient Execution Feedback}
\label{sec:motivation_feedback}
Cloud agents rely on execution feedback from edge agents to evaluate task progress, identify failures, and revise execution plans. However, such feedback may be incomplete or delayed. Among the 60 AgBench tasks executed in HCL mode, 36 (60.0\%) exhibit incomplete or delayed execution feedback.

\begin{figure}[!t]
    \centering
    \includegraphics[width=\columnwidth]
        {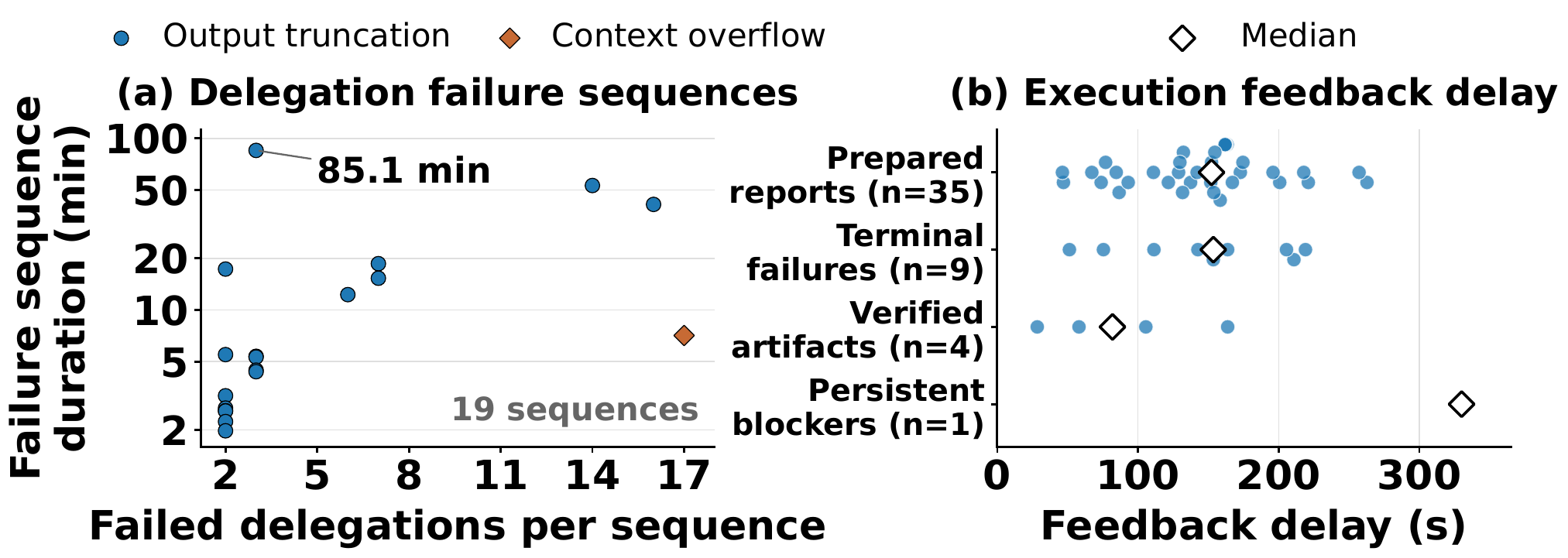}
    \caption{Impact of insufficient execution feedback in HCL mode. (a) Number of consecutive failed delegations and their cumulative duration. (b) Distribution of feedback delays across four execution scenarios.}
    \label{fig:mot_p2}
\end{figure}

\textbf{Incomplete Failure Reporting.}
Among the 282 subtask delegations in HCL mode, execution feedback omits the underlying causes of failure in 108 cases (38.3\%), including 91 cases of output truncation and 17 cases of context overflow. In 79 of these 108 cases (73.1\%), the next subtask delegated by the cloud agent fails for the same reason.

To quantify the impact of incomplete feedback, we identify sequences of two or more consecutive subtask delegations that fail for the same reason. We measure the duration of each sequence from the first failure detected until the cloud agent receives feedback from the last failed delegation. Fig.~\ref{fig:mot_p2}(a) shows 19 such sequences across 12 tasks, each involving 2 to 17 consecutive failed delegations. Eleven of the 19 failure sequences (57.9\%) last more than five minutes, with the longest lasting 85.1 minutes. Without detailed failure information, cloud agents may repeatedly delegate subtasks without resolving the underlying problems.

\textbf{Delayed Execution Feedback.}
We further examine feedback delays in four scenarios: prepared execution reports, detected terminal failures, verified task artifacts, and persistent execution blockers. We define feedback delay as the interval between the generation of a result or the detection of a problem at the edge and the receipt of the corresponding feedback by the cloud agent.

Fig.~\ref{fig:mot_p2}(b) shows the distribution of feedback delays across 46 subtask delegations involving 30 tasks. Feedback delays exceed two minutes in 69.6\% (32/46) of these delegations. The median delays for prepared execution reports and detected terminal failures reach 152.3 and 153.6 seconds, respectively. Without timely feedback, cloud agents cannot promptly intervene to prevent ineffective execution.

\begin{boxH}
\textbf{Observation 2:}
\textit{Cloud and edge agents need to synchronize execution progress and failure information in a timely manner to avoid repeated failures and enable timely intervention.}
\end{boxH}

\textbf{Summary.} These observations highlight the need to determine what information to synchronize between cloud and edge agents and when to synchronize it to support informed decisions throughout task execution in cloud-edge agent systems.

%% file: sections/method.tex
In this section, we first discuss the design challenges of \method (Section~\ref{sec:design_challenges}) and then present an overview of the \method architecture (Section~\ref{sec:overview}). We further describe how \method defines agent states (Section~\ref{sec:state_representation}) and when \method performs state synchronization and execution control (Section~\ref{sec:state_synchronization}).

\subsection{Design Challenges}
\label{sec:design_challenges}
The observations in Section~\ref{sec:motivation} highlight the importance of timely information exchange between cloud and edge agents. To this end, we propose \method, a state synchronization layer that collects decision-relevant information from both cloud and edge environments and synchronizes the collected information between agents in a timely manner.

\begin{itemize}
    \item \textbf{Diverse and Dynamic Information Requirements.} Determining what information to include in agent states to support decision-making is challenging, as information requirements vary across tasks and change dynamically during execution. For instance, image processing may require information about available GPU resources, whereas software installation may depend on the operating system and installed dependencies. Even within the same task, the cloud agent may initially require information about available tools and computational resources on the edge for task delegation. As execution progresses, the cloud agent may further require intermediate results, failure causes, and environmental changes to determine whether and how to revise the execution plan.

    \item \textbf{Uncertain Timing of State Synchronization and Execution Control.} Determining when to synchronize agent states and intervene in task execution is challenging, as both cloud and edge agents need up-to-date information to make informed decisions without incurring excessive communication overhead. For instance, before delegating a subtask or revising an execution plan, the cloud agent may require the latest execution states from the edge agent. Furthermore, during a long-running subtask, the cloud agent may revise the execution plan based on newly acquired information, requiring the edge agent to interrupt its ongoing execution and adopt the updated plan to avoid unnecessary actions.
\end{itemize}

To address above challenges, \method incorporates two key techniques: \textit{agent-driven state representation} for capturing diverse and dynamic information requirements and \textit{event-driven state synchronization} for coordinating information exchange and agent execution.

\subsection{Overview}
\label{sec:overview}
\begin{figure}[t]
    \centering
    \includegraphics[width=0.5\textwidth]{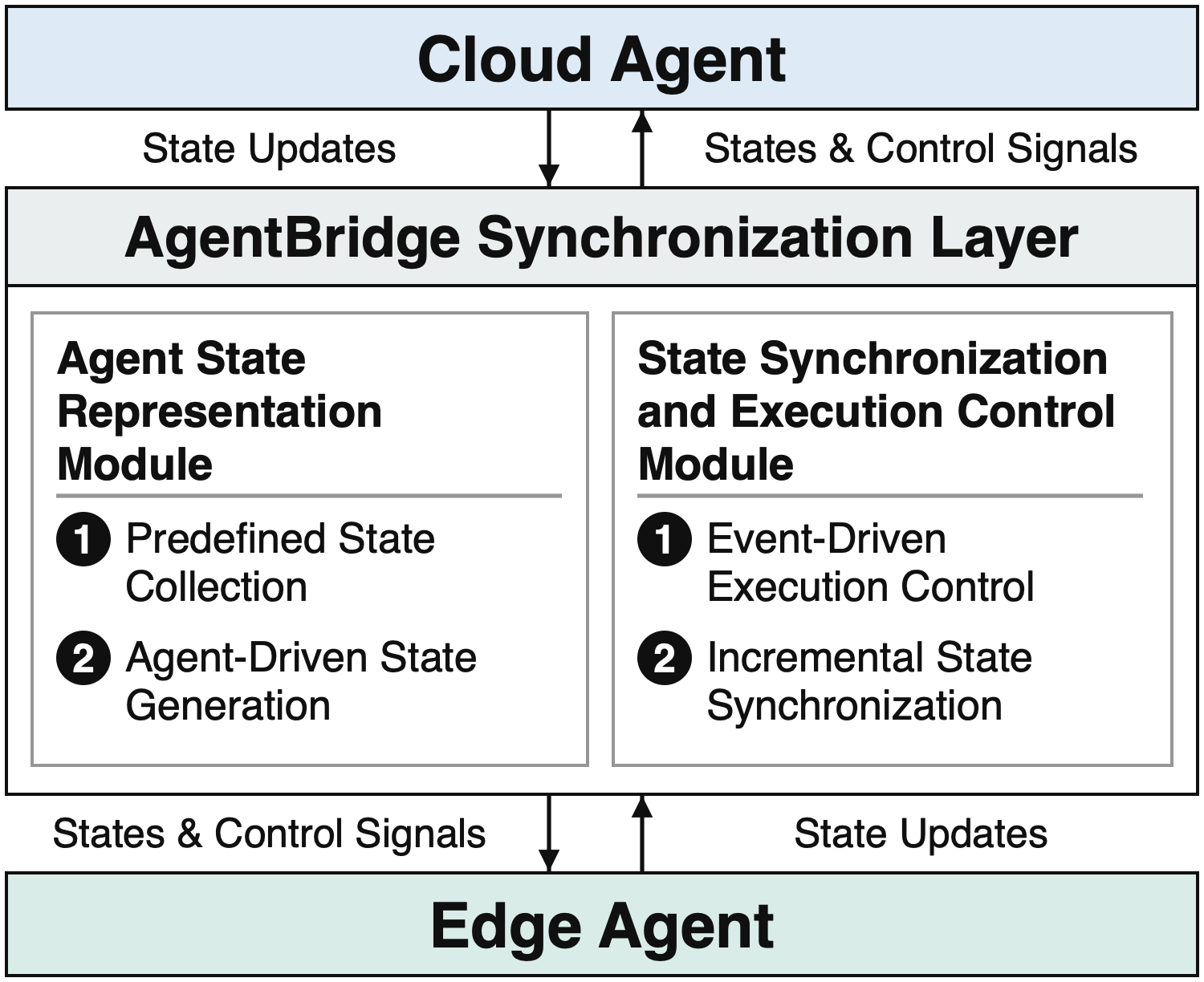}
    \caption{Architecture and placement of \method in cloud--edge agent systems.}
    \label{fig:agentbridge_overview}
\end{figure}

Fig.~\ref{fig:agentbridge_overview} shows the architecture and placement of \method, which serves as an intermediate layer between cloud and edge agents. \method consists of two key modules: the \textit{agent state representation module} and the \textit{state synchronization and execution control module}. 
The \textit{agent state representation module} collects state information from both cloud and edge agents and maintains it in a shared state space. The \textit{state synchronization and execution control module} determines when to synchronize agent states and coordinates subtask execution across cloud and edge agents.
Together, these modules enable both agents to make decisions and execute subtasks based on up-to-date state information. As a pluggable synchronization layer, \method can be integrated into various cloud--edge agent systems supporting different collaboration modes, including HCL and HLL.

\subsection{Agent State Representation}
\label{sec:state_representation}

\textbf{State Definition.}
In \method, a state is defined as a collection of decision-relevant information about the cloud--edge agent system at a given time, including the execution environments, task progress, and operational status of both agents. Particularly, state information in \method comes from two sources: predefined state collection and agent-driven state generation. The former captures common information that can be specified in advance, while the latter enables agents to autonomously incorporate task-specific information as execution progresses.

\textbf{Predefined State Collection.}
\method predefines a set of state fields covering execution environments, resource configurations, software dependencies, tool execution, and runtime events. Depending on the type of state field, the corresponding information is collected during task initialization, at subtask boundaries, or in response to specific runtime events. Let $\mathcal{F}=\{f_1,f_2,\ldots,f_N\}$ denote a set of $N$ predefined collection functions, each responsible for retrieving a specific type of state information. For example, one function queries the package manager to obtain installed packages and their versions, while another monitors tool invocations to capture execution results and failures. The predefined state information collected at time $t$ is represented as
\begin{equation}
    \mathcal{S}^{p}(t) =
    \bigcup_{f_i \in \mathcal{F}(t)} f_i(t),
\end{equation}
where $\mathcal{F}(t) \subseteq \mathcal{F}$ denotes the collection functions triggered at time $t$, and $f_i(t)$ returns the corresponding set of observations.
Table~\ref{tab:predefined_states} in Appendix~\ref{app:predefined_states} summarizes the predefined collection fields and their respective collection times.

\textbf{Agent-Driven State Generation.}
While predefined state fields capture common execution information, The information required for decision-making varies across tasks and changes dynamically during execution. To accommodate these requirements, \method leverages the reasoning capabilities of cloud and edge agents to autonomously identify additional task-specific state information.

When generating a subtask, the cloud or edge agent is instructed by \method to evaluate the current execution context and identify additional state information required for subsequent subtasks within the same LLM inference. Given the execution context $\mathcal{C}_i^t$ of agent $i$ at reasoning step $t$, the inference process is expressed as
\begin{equation}
    (a_i^t,\mathcal{R}_i^t)
    = \mathrm{LLM}_i(\mathcal{C}_i^t),
\end{equation}
where $i \in \{c,e\}$ denotes the cloud or edge agent, respectively, $a_i^t$ denotes the generated subtask, and $\mathcal{R}_i^t$ denotes the set of additional state requirements identified during inference. For each requirement $r \in \mathcal{R}_i^t$, the agent either generates the corresponding state information through reasoning or retrieves it through function calls~\footnote{A function call invokes a programmatic interface to retrieve specific information identified by the agent during reasoning.}. Let $g(r)$ denote the set of observations obtained for requirement $r$. The resulting agent-generated state information is given by
\begin{equation}
    \mathcal{S}^{a}(t) =
    \bigcup_{i \in \{c,e\}}
    \bigcup_{r \in \mathcal{R}_i^t} g(r).
\end{equation}

This design offers two benefits. First, \method dynamically extends the state space to accommodate task-specific information. Second, by integrating state generation into the existing reasoning process, \method avoids the overhead of additional LLM inference rounds for state generation.

\textbf{State Structure and Storage.}
\method maintains a shared state space by integrating observations from predefined state collection $\mathcal{S}^{p}(t)$ and agent-driven state generation $\mathcal{S}^{a}(t)$. At time $t$, the set of newly collected observations is given by
\begin{equation}
    \mathcal{O}(t) =
    \mathcal{S}^{p}(t) \cup \mathcal{S}^{a}(t).
\end{equation}

Specifically, \method represents each state entry using a unified record structure given by
\begin{equation}
    s_j = \langle id_j, x_j, b_j, t_j \rangle,
\end{equation}
where $id_j$ is the unique record identifier, $x_j$ contains the state information, $b_j$ indicates its source (e.g., configuration, programmatically collected information, or agent-generated information), and $t_j$ is the timestamp.

For each task, \method initializes an empty state table in memory. As execution progresses, collected information is added to the table. The state is updated as follows:
\begin{equation}
    \mathcal{S}(t) =
    \mathrm{Update}(\mathcal{S}(t-1),\mathcal{O}(t)).
\end{equation}
Upon task completion, \method saves all state records to a log file and releases the allocated memory. Maintaining state records in memory enables efficient state retrieval and updates, while releasing the allocated memory upon task completion prevents state records from accumulating across tasks.

\subsection{State Synchronization and Execution Control}
\label{sec:state_synchronization}

\begin{figure}[t]
    \centering
    \includegraphics[width=\columnwidth]{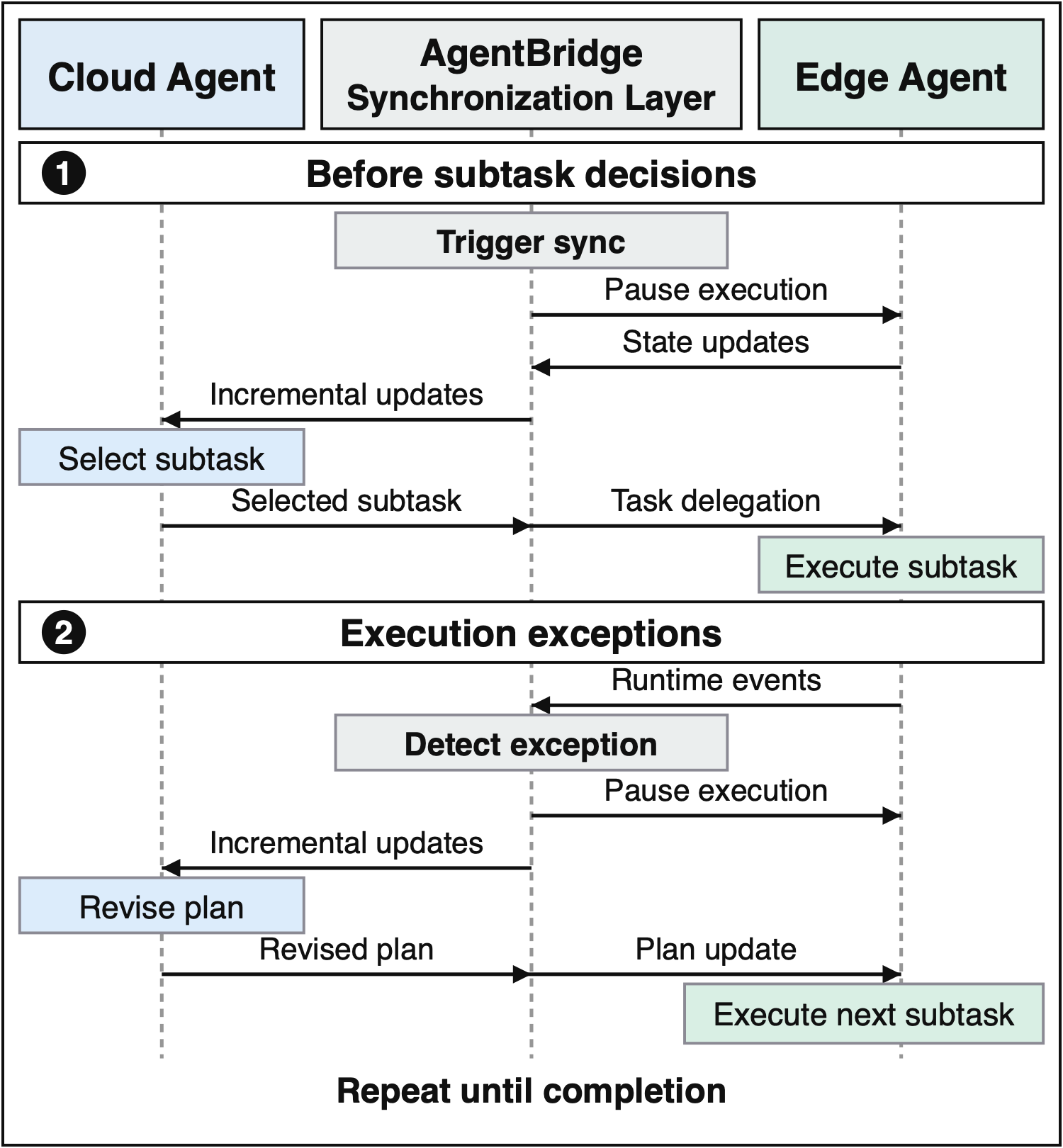}
    \caption{Event-driven execution control in \method under the HCL mode.}
    \label{fig:agentbridge_flow}
\end{figure}

To ensure that cloud and edge agents make decisions and execute subtasks based on up-to-date state information while minimizing communication overhead, \method combines event-driven execution control with incremental state synchronization. The former determines when to synchronize states and intervene in task execution, while the latter determines which state records to transmit during each synchronization.

\textbf{Event-Driven Execution Control.}
The information required by cloud and edge agents may change throughout task execution. Synchronizing states at fixed intervals may delay the delivery of critical information or incur unnecessary communication overhead. To address this issue, \method triggers state synchronization in response to two types of events: \textit{subtask decisions} and \textit{execution exceptions}. Fig.~\ref{fig:agentbridge_flow} illustrates how \method coordinates state synchronization and execution control in HCL mode, using repeated execution failures as an example of an execution exception.

\textit{Subtask decisions.}
Before a cloud or edge agent determines the next subtask, \method triggers state synchronization to ensure that the agent has access to up-to-date information. For instance, the cloud agent may need to verify the availability of software dependencies on the edge before delegating a subtask. Similarly, the edge agent may need to obtain the latest execution plan from the cloud agent before proceeding with the next subtask.

\textit{Execution exceptions.}
During subtask execution, agents may encounter various exceptions, such as repeated tool failures, execution timeouts, output length limits, and inference failures. Waiting until the next subtask decision to synchronize states may lead to ineffective execution or even task failures. To enable timely intervention, \method monitors runtime events and triggers an additional round of state synchronization when predefined exception conditions are met. For example, three consecutive batches of failed tool calls without any changes to the monitored files trigger an additional synchronization with the cloud agent. Appendix~\ref{app:execution_exceptions} details the exception conditions and corresponding intervention mechanisms in both HCL and HLL modes.

Formally, let $d_t$ indicate whether an agent is about to make a subtask decision at time $t$, and let $\mathcal{E} = \{e_1, e_2, \ldots, e_M\}$ denote a set of $M$ predefined exception conditions. Each $e_j(t)$ is a binary indicator specifying whether the corresponding condition is satisfied at time $t$. The synchronization trigger is defined as
\begin{equation}
    \gamma_t =
    \begin{cases}
        1, & d_t = 1 \ \text{or}\
        \displaystyle\bigvee_{j=1}^{M} e_j(t) = 1, \\
        0, & \text{otherwise}.
    \end{cases}
\end{equation}

When synchronization is triggered, \method temporarily suspends task execution until synchronization is complete. The synchronized states are then incorporated into the agent's execution context, enabling the agent to determine the next subtask or revise the current execution plan.

\textbf{Incremental State Synchronization.}
Although the system state evolves throughout task execution, much of the state information may remain unchanged between consecutive synchronizations. Repeatedly transmitting the entire system state introduces redundant communication and increases the input context length of both agents. To reduce this overhead, \method transmits only the state records generated since the last successful synchronization.

Specifically, \method maintains the timestamp of the last successfully synchronized state record. At each synchronization, \method transmits all state records generated since the previous successful synchronization. Let $t_{\mathrm{last}}$ denote the timestamp of the last synchronized record. The set of state records to be transmitted at time $t$ is given by
\begin{equation}
    \Delta\mathcal{S}(t) =
    \{s_j \mid t_{\mathrm{last}} < t_j \leq t\}.
\end{equation}
This design avoids retransmitting previously synchronized state records, reducing both communication overhead and the input context length of the agents.

\begin{algorithm}[t]
\caption{Overall Workflow of \method}
\label{alg:state_sync}
\begin{algorithmic}[1]

\Require Task $\tau$, execution mode $m$, 
         exception conditions $\mathcal{E}_m$
\Ensure Task execution result

\State $\mathcal{S} \gets \emptyset$,
       $t_{\mathrm{last}} \gets -\infty$
\State $d_t \gets 0$, $\gamma_t \gets 0$
\Statex \algcomment{State Collection}
\State \textbf{upon} a state collection event at time $t$
\State \hspace{\algorithmicindent}
    $\mathcal{O}(t) \gets
    \mathcal{S}^{p}(t) \cup \mathcal{S}^{a}(t)$
\State \hspace{\algorithmicindent}
    $\mathcal{S} \gets
    \Call{Update}{\mathcal{S},\mathcal{O}(t)}$
\Statex \algcomment{State Synchronization and Execution Control}
\While{task $\tau$ is not completed}
    \State $d_t \gets \Call{SubtaskDecisionEvent}{}$
    \State $\gamma_t \gets
        d_t \lor \displaystyle\bigvee_{e_j \in \mathcal{E}_m} e_j(t)$
    \If{$\gamma_t = 1$}
        \State \Call{SuspendExecution}{}
        \State $\Delta\mathcal{S}(t) \gets
            \{s_j \in \mathcal{S} \mid
            t_{\mathrm{last}} < t_j \leq t\}$
        \State \Call{Synchronize}{$\Delta\mathcal{S}(t)$}
        \State \Call{UpdateContext}{$\Delta\mathcal{S}(t)$}
        \State $t_{\mathrm{last}} \gets t$
        \State \Call{DetermineNextSubtask}{}
        \State $d_t \gets 0$, $\gamma_t \gets 0$
    \EndIf
    \State \Call{ExecuteNextStep}{}
\EndWhile
\State \Call{SaveLog}{$\mathcal{S}$}
\State \Call{ReleaseMemory}{$\mathcal{S}$}
\State \Return task execution result

\end{algorithmic}
\end{algorithm}

Algorithm~\ref{alg:state_sync} summarizes the overall workflow of \method. Together, the \textit{agent state representation module} and the \textit{state synchronization and execution control module} enable timely synchronization of decision-relevant information while minimizing redundant communication.

%% file: sections/evaluation.tex
\providecommand{\tbd}[1]{\textcolor{red}{[#1]}}

In this section, we evaluate \method by addressing the following five research questions: (1)~Does \method improve task success rates and reduce task completion time compared with existing cloud--edge agent systems (Section~\ref{sec:eval-overall})? (2)~Do these improvements generalize across hardware platforms (Section~\ref{sec:eval-platform})? (3)~How does \method perform under resource contention (Section~\ref{sec:eval-concurrency})? (4)~How much does each mechanism contribute to the overall performance of \method (Section~\ref{sec:eval-sources})? (5)~What drives the performance gains of \method, and what additional overhead does it introduce (Section~\ref{sec:eval-discussion})?

\subsection{Experimental Setup}
\label{sec:eval-setup}

\textbf{Testbed.}
Table~\ref{tab:devices} summarizes the specifications of the two edge devices used in our testbed. Each device hosts the edge agent and its local environment, while the cloud agent is accessed through the cloud provider's API. We evaluate the overall performance of \method and conduct the ablation study on the NVIDIA DGX Spark. We further evaluate \method on the AMD Ryzen AI Max+~395 to assess its performance across different hardware platforms.

\begin{table}[ht]
\centering
\caption{Specifications of the two edge devices used in our experiments.}
\label{tab:devices}
\footnotesize
\begin{tabular}{@{}p{1.6cm}p{3.0cm}p{3.3cm}@{}}
\toprule
 & \textbf{DGX Spark} & \textbf{Max+ 395} \\
\midrule
Processor         & NVIDIA GB10 (Arm)             & Ryzen AI Max+ 395 (x86) \\
Cores/threads     & 20 / 20 (up to 3.9\,GHz)      & 16 / 32 (up to 5.19\,GHz) \\
GPU               & Blackwell (sm\_121)           & Radeon 8060S (gfx1151) \\
Memory            & 128\,GB LPDDR5X               & 128\,GB LPDDR5X \\
Mem.\ BW          & 273\,GB/s                     & 256\,GB/s \\
OS                & DGX OS 7.2.3                  & Ubuntu 26.04.1 LTS \\
Engine            & llama.cpp                     & llama.cpp \\
Backend           & CUDA 13.0                     & Vulkan (Mesa 26.0.8) \\
\bottomrule
\end{tabular}

\end{table}

\textbf{LLMs and Inference Settings.}
For a fair comparison, we use the same edge and cloud LLMs across all experiments. For the edge agent, we deploy Qwen3.8-27B~\cite{qwen38} with UD-Q6\_K\_L quantization~\cite{unsloth_qwen38_gguf} using llama.cpp~\cite{llamacpp} (commit \texttt{0b5be7e4}). We enable FlashAttention~\cite{dao2022flashattention}, an 8-bit key--value (KV) cache, and speculative decoding with multi-token prediction~\cite{gloeckle2024mtp} using up to two draft tokens. We disable thinking mode and set the context window and maximum output length to 65{,}536 and 8{,}192 tokens, respectively. For the cloud agent, we use DeepSeek-V4.1-Flash~\cite{xu2026deepseek-v41} with high reasoning effort, a context window of 1{,}000{,}000 tokens, and a maximum output length of 384{,}000 tokens per request.

\textbf{Benchmark and Tasks.}
We evaluate \method on all 60 tasks in AgBench~\cite{han2026agbench}, covering eight categories, including local file analysis, information retrieval, multimedia processing, scientific computing, and complex terminal-based problem solving. These tasks vary in their requirements for tools, software dependencies, network access, and permissions, and often involve multiple rounds of execution and error recovery, creating opportunities for state divergence between cloud and edge agents. Each task runs in an isolated Docker container and is evaluated by a task-specific verifier hidden from the agents.

\textbf{Execution Protocol.}
We execute tasks sequentially and reset the environment before each attempt. Each attempt is subject to a time limit of 7{,}200 seconds, with no restrictions on the number of inference steps, tool calls, or communication rounds. An attempt is considered successful if the verifier assigns a full score within the time limit. Failed attempts are classified as either timeouts or incorrect results.

\textbf{Baselines and \method.}
We evaluate \method under the two hybrid execution modes introduced in Section~\ref{sec:Background} and compare it against five baselines. Specifically, we integrate \method as a synchronization layer between the cloud and edge agents in the classic HCL and HLL implementations, resulting in two variants, denoted by \method-HCL and \method-HLL, respectively.

\begin{itemize}[leftmargin=*]

    \item \textbf{Cloud-Led Execution.}
    We compare \method-HCL against three baselines.
    Classic \textit{HCL} delegates one subtask at a time to the edge agent and returns execution feedback to the cloud agent only upon subtask completion.
    \textit{EcoAgent}~\cite{EcoAgent} delegates a sequence of actions to the edge agent for local execution and verification, requesting cloud replanning only when an action fails verification.
    \textit{PEVR}~\cite{HybridMAS} enables the cloud agent to review execution progress every eight edge execution steps and revise the plan if necessary.

    \item \textbf{Local-Led Execution.}
    We compare \method-HLL against two baselines.
    Classic \textit{HLL} allows the edge agent to request cloud assistance on demand and automatically triggers consultation upon output truncation or verification failures.
    \textit{EVA}~\cite{HybridMAS} enables the cloud agent to review execution progress every eight edge execution steps and provide advice without directly modifying the execution plan.

\end{itemize}

We implement all five baselines and both variants of \method on the same agent framework, Pi Coding Agent v0.84.1~\cite{zechner2026pi}. Table~\ref{tab:baselines} summarizes what information cloud and edge agents exchange and when communication is triggered for each method.

\begin{table*}[t]
\centering
\caption{Comparison of information exchange and communication triggers between cloud and edge agents.}
\label{tab:baselines}
\small
\renewcommand{\arraystretch}{1.25}
\setlength{\tabcolsep}{6pt}
\begin{tabularx}{\textwidth}{
    @{}
    c
    l
    >{\raggedright\arraybackslash\hsize=1.1\hsize}X
    >{\raggedright\arraybackslash\hsize=0.9\hsize}X
    @{}
}
\toprule
\textbf{Mode} &
\textbf{Method} &
\textbf{Communication Triggers} &
\textbf{Information Exchanged} \\
\midrule

\multirow{4}{*}{\shortstack{Cloud-Led\\Execution}}
& HCL
& Subtask completion
& Execution feedback and output file paths \\
\addlinespace[3pt]

& EcoAgent
& Local action verification failure
& Summary of execution observations \\
\addlinespace[3pt]

& PEVR
& Every eight edge execution steps
& Execution trace \\
\addlinespace[3pt]

& \textbf{\method-HCL}
& Subtask decisions or execution exceptions
& \method states \\

\midrule

\multirow{3}{*}{\shortstack{Local-Led\\Execution}}
& HLL
& Edge-initiated consultation, output truncation,
or verification failure
& Consultation requests and tool results \\
\addlinespace[3pt]

& EVA
& Every eight edge execution steps
& Execution trace \\
\addlinespace[3pt]

& \textbf{\method-HLL}
& Subtask decisions or execution exceptions
& \method states \\

\bottomrule
\end{tabularx}
\end{table*}

\textbf{Metrics.}
We evaluate task success and execution efficiency using the following metrics
\begin{itemize}[leftmargin=*]
    \item \textbf{Success Rate (SR).} We define SR as the percentage of the 60 tasks successfully completed in a single run. To further assess task success across three independent runs, we report pass@3 and pass\(^3\)~\cite{yao2024tau}, which measure the number of tasks successfully completed in at least one run and in all three runs, respectively.
  \item \textbf{Completion Time.} We measure completion time as the wall-clock time of each task attempt. We report the average completion time across all attempts (\textit{All}), failed attempts (\textit{Failed}), and successful attempts on tasks that all methods complete successfully at least once (\textit{Common}).
\end{itemize}

\subsection{Overall Performance}
\label{sec:eval-overall}

\begin{table*}[t]
\centering
\caption{Performance on the DGX Spark over three independent runs. SR denotes the task success rate. Pass@3 and pass$^3$ denote the numbers of tasks solved in at least one and all three runs, respectively. Common, Failed, and All denote the mean completion times for successful attempts on commonly solved tasks, failed attempts, and all attempts, respectively. SR, Failed, and All are reported as mean $\pm$ standard deviation across runs. The best results are highlighted in bold.}
\label{tab:overall}
\footnotesize
\begin{tabular*}{\linewidth}{@{\extracolsep{\fill}}llcccccc@{}}
\toprule
 & & \multicolumn{3}{c}{\textbf{Task success}} & \multicolumn{3}{c}{\textbf{Completion time (min)}} \\
\cmidrule(lr){3-5}\cmidrule(lr){6-8}
\textbf{Mode} & \textbf{Method} & SR (\%) & pass@3 & pass$^3$ & Common & Failed & All \\
\midrule
\multirow{4}{*}{Cloud-led}
 & HCL      & $54.44\pm1.92$ & 43 & 21 & 19.91 & $85.40\pm6.84$ & $50.12\pm4.42$ \\
 & EcoAgent & $50.00\pm2.89$ & 41 & 16 & 25.95 & $68.82\pm6.33$ & $47.76\pm4.74$ \\
 & PEVR     & $55.00\pm6.01$ & 42 & 24 & 6.92 & $39.93\pm2.33$ & $22.24\pm1.27$ \\
 & \method-HCL & $\boldsymbol{72.78\pm3.47}$ & \textbf{49} & \textbf{38} & 12.24 & $34.54\pm2.26$ & $25.96\pm2.89$ \\
\midrule
\multirow{3}{*}{Local-led}
 & HLL      & $56.67\pm4.41$ & 45 & 22 & 7.51 & $27.43\pm12.66$ & $18.92\pm3.26$ \\
 & EVA      & $57.22\pm5.85$ & 46 & 23 & 7.08 & $26.02\pm6.44$ & $16.26\pm2.41$ \\
 & \method-HLL & $69.44\pm5.36$ & \textbf{49} & 34 & \textbf{5.66} & $\boldsymbol{17.77\pm2.65}$ & $\boldsymbol{12.50\pm1.36}$ \\
\bottomrule
\end{tabular*}
\end{table*}

Table~\ref{tab:overall} shows that \method achieves the highest success rate in both execution modes. In cloud-led execution, \method-HCL achieves an average success rate of 72.8\%, compared with 50.0\%--55.0\% for other baselines. In local-led execution, \method-HLL achieves an average success rate of 69.4\%, outperforming HLL and EVA by 12.7 and 12.2 percentage points, respectively. Furthermore, \method demonstrates greater consistency across runs. Specifically, \method-HCL and \method-HLL successfully complete 38 and 34 tasks in all three runs, respectively, compared with 16--24 tasks for other baselines.

\begin{figure}[t]
\centering
\includegraphics[width=\linewidth]{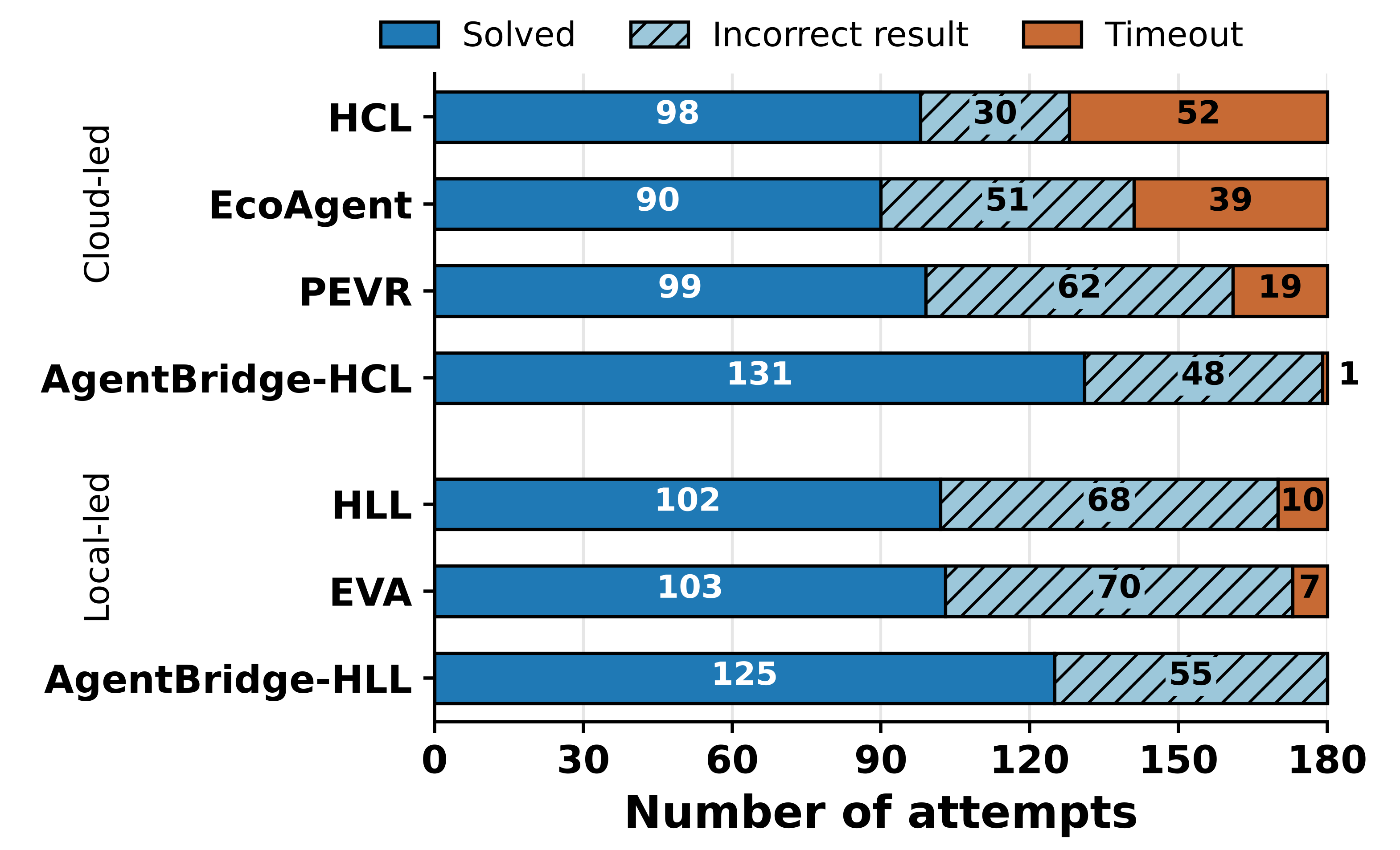}
\caption{Distribution of task execution outcomes for each method across 180 attempts (60 tasks over three runs).}
\label{fig:outcomes}
\end{figure}

Fig.~\ref{fig:outcomes} shows that the improvement in task success rate achieved by \method-HCL over HCL and EcoAgent is primarily attributed to a reduction in timeouts. Of the 180 attempts, only one times out with \method-HCL, compared with 52 for HCL and 39 for EcoAgent. In HCL, 44 of the 52 timeouts involve at least one subtask that runs for more than an hour, during which the cloud agent waits for execution feedback and cannot intervene. In contrast, \method-HCL interrupts subtask execution and returns control to the cloud agent when repeated failures are detected.
\method also reduces the number of incorrect results compared with PEVR, HLL, and EVA. Although these baselines experience fewer timeouts than HCL and EcoAgent, they produce 62--70 incorrect results, compared with 48 for \method-HCL and 55 for \method-HLL. 

Table~\ref{tab:overall} further shows that \method reduces average task completion time in both execution modes. \method-HCL achieves an average completion time of 26.0 minutes, approximately half that of HCL (50.1 minutes) and EcoAgent (47.8 minutes). The reduction in completion time over HCL is largely due to fewer timeouts. Specifically, timeouts contribute 34.7 minutes to the average completion time of HCL, compared with only 0.7 minutes for \method-HCL. Among all methods, \method-HLL achieves the shortest average completion time of 12.5 minutes, compared with 18.9 minutes for HLL and 16.3 minutes for EVA.

\begin{figure}[t]
\centering
\includegraphics[width=\linewidth]{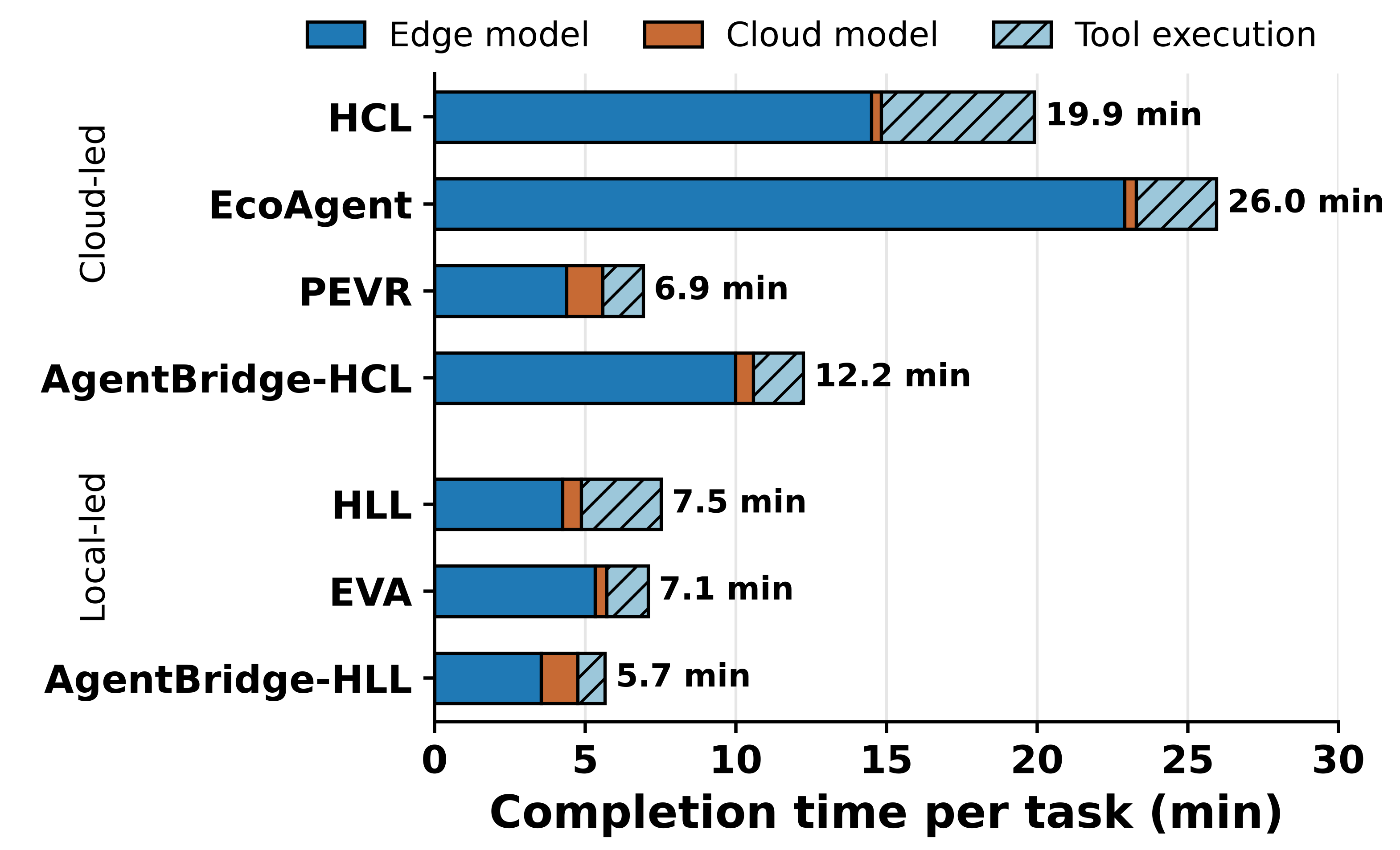}
\caption{Breakdown of average task completion time for the 30 commonly solved tasks. Tool execution accounts for all non-inference time.}
\label{fig:time}
\end{figure}

Fig.~\ref{fig:time} shows that the reduction in task completion time extends beyond the reduction in timeouts. Across successful attempts on the 30 commonly solved tasks, \method-HCL achieves an average completion time of 12.2 minutes, compared with 19.9 and 26.0 minutes for HCL and EcoAgent, respectively. Similarly, \method-HLL achieves an average completion time of 5.7 minutes, compared with 7.5 and 7.1 minutes for HLL and EVA, respectively. PEVR is the only cloud-led baseline that outperforms \method-HCL in terms of completion time, averaging 6.9 minutes on commonly solved tasks and 22.2 minutes across all attempts. However, its task success rate is 17.8 percentage points lower than that of \method-HCL.

\subsection{Performance Across Hardware Platforms}
\label{sec:eval-platform}

\begin{table}[t]
\centering
\caption{Performance on the AMD Ryzen AI Max+~395.
SR denotes the task success rate. Common and All denote
the average completion times for successful attempts on
commonly solved tasks and all attempts, respectively.
The best results are highlighted in bold.}
\label{tab:overall395}
\footnotesize
\renewcommand{\arraystretch}{1.15}
\begin{tabular*}{\linewidth}{@{\extracolsep{\fill}}llccc@{}}
\toprule
 & & & \multicolumn{2}{c}{\textbf{Completion time (min)}} \\
\cmidrule(lr){4-5}
\textbf{Mode} & \textbf{Method} & \textbf{SR (\%)} & Common & All \\
\midrule
\multirow{4}{*}{Cloud-led}
 & HCL         & 60.00 & 24.40 & 51.16 \\
 & EcoAgent    & 71.67 & 29.70 & 46.76 \\
 & PEVR        & 68.33 & 6.86  & 18.48 \\
 & \method-HCL & \textbf{73.33} & 12.32 & 25.16 \\
\midrule
\multirow{3}{*}{Local-led}
 & HLL         & 58.33 & \textbf{4.95} & 18.98 \\
 & EVA         & 61.67 & 6.30  & 14.45 \\
 & \method-HLL & 66.67 & 5.65  & \textbf{11.18} \\
\bottomrule
\end{tabular*}
\end{table}

Table~\ref{tab:overall395} shows that \method consistently achieves the highest task success rate in both execution modes on the Max+~395. In cloud-led execution, \method-HCL achieves a success rate of 73.3\%, outperforming HCL by 13.3 percentage points. Although EcoAgent achieves a comparable success rate of 71.7\%, its average completion time is substantially longer than that of \method-HCL (46.8 vs. 25.2 minutes). In local-led execution, \method-HLL achieves a success rate of 66.7\%, compared with 58.3\% for HLL and 61.7\% for EVA.

In terms of average completion time across all attempts, \method-HCL reduces completion time by 50.8\% compared with HCL (51.2 minutes), with only one timeout across 60 attempts, compared with 16 for HCL. \method-HLL achieves the shortest average completion time among methods at 11.2 minutes. Consistent with the results on the DGX Spark, PEVR achieves a shorter completion time than \method-HCL at the expense of a lower task success rate.

\subsection{Performance under Resource Contention}
\label{sec:eval-concurrency}

To evaluate the performance of \method under resource contention, we execute eight tasks concurrently on the DGX Spark. All eight tasks share a single edge model instance and a KV cache with a total capacity of 65{,}536 tokens. We evaluate each method on all 60 tasks in a single run.

\begin{table}[t]
\centering
\caption{Performance on the DGX Spark with one task and eight concurrent tasks. SR denotes the task success rate, and Time denotes the average completion time across all attempts. Single-task results are averaged over three runs. Timeouts denote the number of timed-out attempts out of 60 under concurrent execution. The best results are highlighted in bold.}
\label{tab:concurrency}
\footnotesize
\setlength{\tabcolsep}{2pt}
\renewcommand{\arraystretch}{1.15}
\begin{tabular*}{\linewidth}{@{\extracolsep{\fill}}llccccc@{}}
\toprule
 & & \multicolumn{2}{c}{\textbf{SR (\%)}} 
 & \multicolumn{2}{c}{\textbf{Time (min)}} 
 & \textbf{Timeouts} \\
\cmidrule(lr){3-4}\cmidrule(lr){5-6}\cmidrule(l){7-7}
\textbf{Mode} & \textbf{Method} 
& 1 task & 8 tasks & 1 task & 8 tasks & 8 tasks \\
\midrule
\multirow{4}{*}{Cloud-led}
 & HCL         & 54.44 & 16.67 & 50.12 & 41.24  & 8 \\
 & EcoAgent    & 50.00 & 0.00  & 47.76 & 119.99 & 60 \\
 & PEVR        & 55.00 & 20.00 & 22.24 & 93.50  & 43 \\
 & \method-HCL & \textbf{72.78} & \textbf{56.67} 
               & 25.96 & 27.44 & 1 \\
\midrule
\multirow{3}{*}{Local-led}
 & HLL         & 56.67 & 23.33 & 18.92 & \textbf{7.05} & 1 \\
 & EVA         & 57.22 & 28.33 & 16.26 & 66.72 & 28 \\
 & \method-HLL & 69.44 & 51.67 & \textbf{12.50} 
               & 15.83 & \textbf{0} \\
\bottomrule
\end{tabular*}
\end{table}

Table~\ref{tab:concurrency} shows that \method is more robust to resource contention than baselines. With eight concurrent tasks, \method-HCL and \method-HLL achieve success rates of 56.7\% and 51.7\%, respectively, compared with at most 20.0\% and 28.3\% for the corresponding baselines. Compared with single-task execution, the average completion times of \method-HCL and \method-HLL increase by 1.5 and 3.3 minutes, respectively, when running eight tasks concurrently.

The performance degradation of other baselines primarily stems from inference failures caused by KV cache exhaustion. These failures terminate 42 of 60 attempts in HLL and affect 90\% of subtask delegations in HCL. Repeated retries result in 60, 43, and 28 timeouts out of 60 attempts for EcoAgent, PEVR, and EVA, respectively. In contrast, \method facilitates recovery by reporting failure causes to the cloud agent and freeing KV cache space. Although approximately 32\% of edge inference requests fail, \method recovers from many of these failures, with only one timeout across 120 task attempts (60 for each execution mode).

\subsection{Ablation Study}
\label{sec:eval-sources}

\begin{table}[t]
\centering
\caption{Ablation study of \method-HCL. Completion time is averaged across all task attempts.}
\label{tab:ablation}
\footnotesize
\setlength{\tabcolsep}{2pt}
\begin{tabular*}{\linewidth}{@{\extracolsep{\fill}}lccccc@{}}
\toprule
\textbf{Variant} &
\shortstack{\textbf{Structured}\\\textbf{State}} &
\shortstack{\textbf{Selective}\\\textbf{Sync.}} &
\shortstack{\textbf{Execution}\\\textbf{Control}} &
\shortstack{\textbf{SR}\\\textbf{(\%)}} &
\shortstack{\textbf{Time}\\\textbf{(min)}} \\
\midrule
HCL & --           & --           & --           & 53.33 & 47.07 \\
State Only          & $\checkmark$ & --           & --           & 53.33 & 51.17 \\
State + Sync        & $\checkmark$ & $\checkmark$ & --           & 55.00 & 48.43 \\
State + Control     & $\checkmark$ & --           & $\checkmark$ & 73.33 & 24.13 \\
\method-HCL         & $\checkmark$ & $\checkmark$ & $\checkmark$ & 76.67 & 25.36 \\
\bottomrule
\end{tabular*}
\end{table}

We evaluate five variants of \method-HCL to quantify the contributions of predefined state collection, agent-driven state generation, and execution control. Table~\ref{tab:ablation} shows that execution control contributes most to the performance gains. Adding execution control to State Only and State + Sync increases their success rates from 53.3\% to 73.3\% and from 55.0\% to 76.7\%, respectively, while reducing average completion times from 51.2 to 24.1 minutes and from 48.4 to 25.4 minutes. Execution control also eliminates all timeouts, compared with 12--17 timeouts without it.
State representation and synchronization complement execution control by providing the cloud agent with up-to-date information for task planning and intervention. With execution control enabled, extending predefined state collection with agent-driven state generation further improves the task success rate from 73.3\% to 76.7\%. 


\subsection{Performance Analysis and Overhead}
\label{sec:eval-discussion}

We further analyze the performance gains and overhead of \method.

\begin{figure}[t]
\centering
\includegraphics[width=\linewidth]{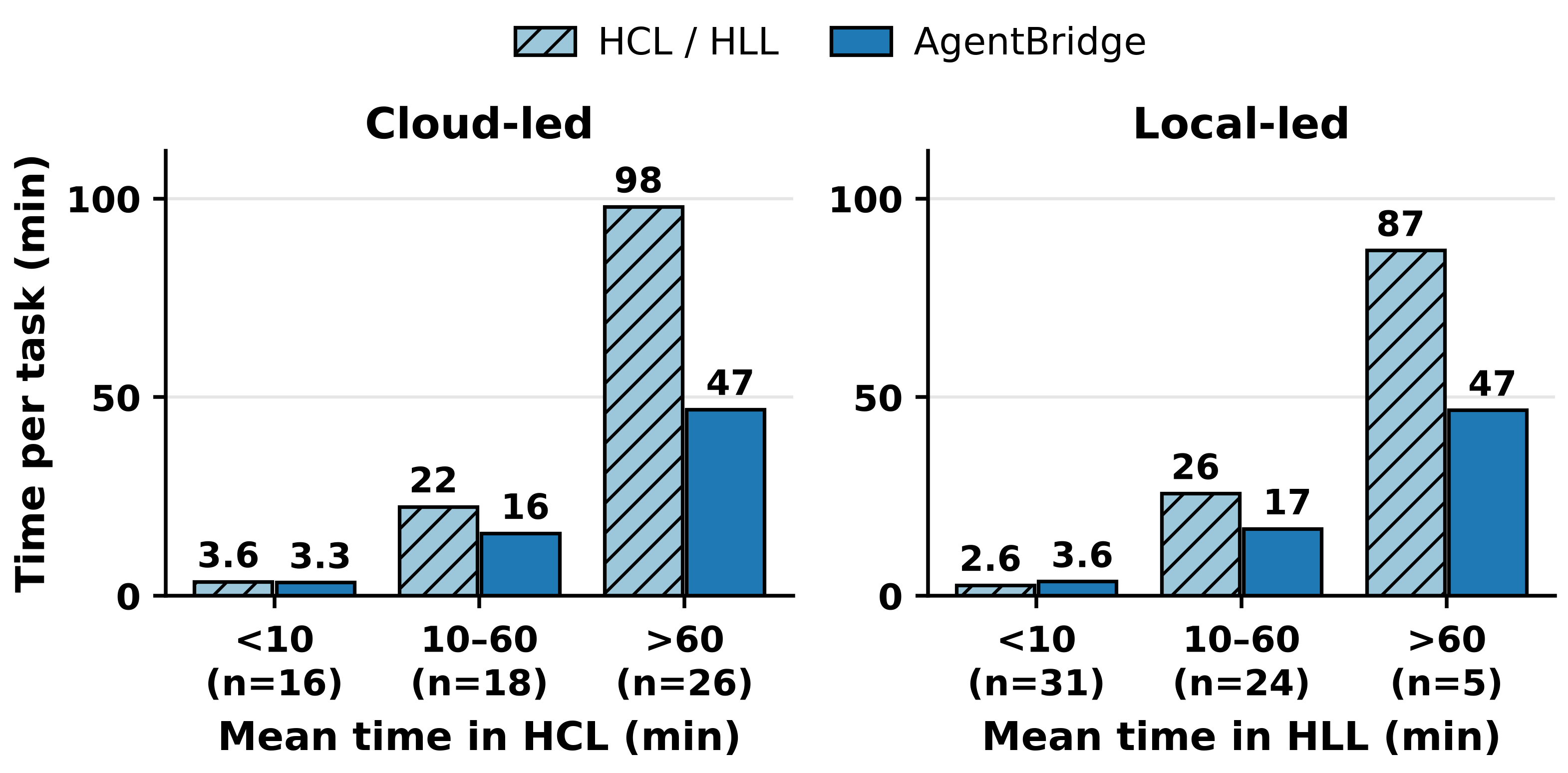}
\caption{Average task completion time on the DGX Spark. Tasks are divided into three groups by execution time. Each bar represents the average completion time per method within a group, and $n$ denotes the number of tasks in that group.}
\label{fig:tasklength}
\end{figure}

\begin{figure}[t]
\centering
\includegraphics[width=\linewidth]{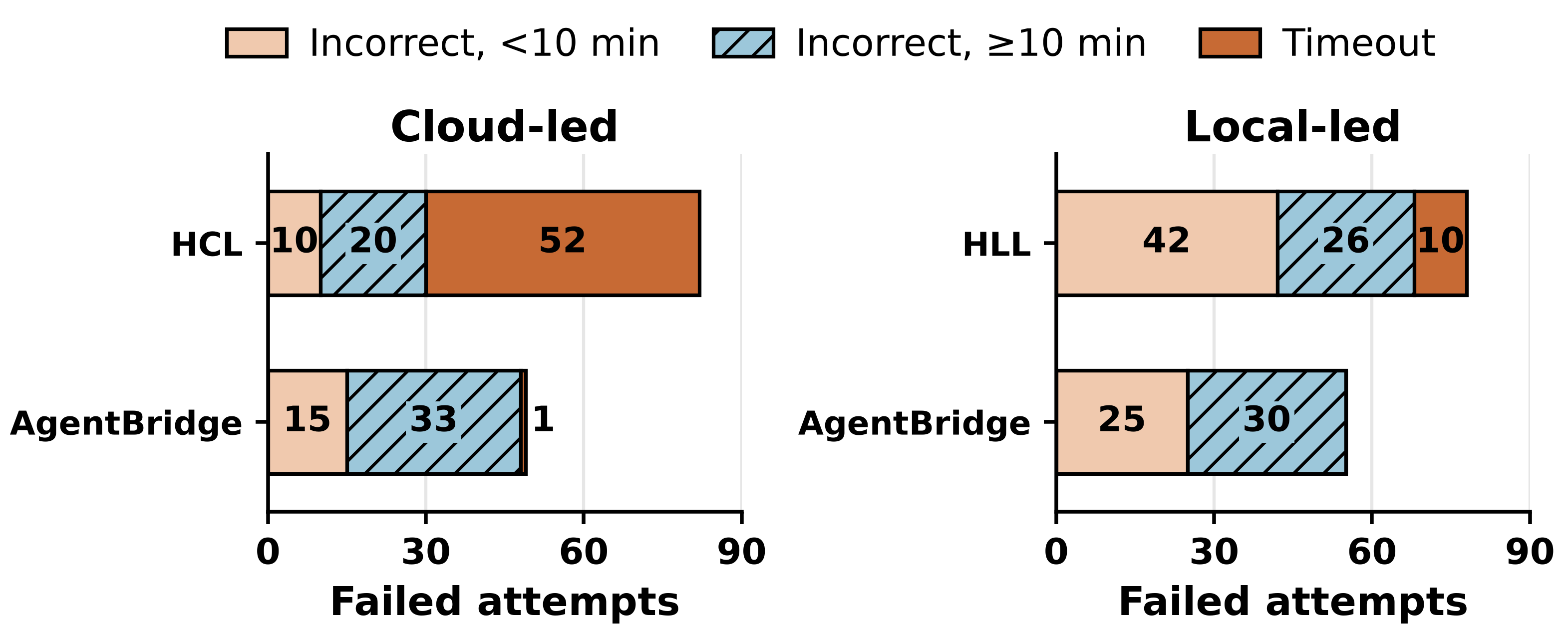}
\caption{Breakdown of failed attempts out of 180 attempts for each method, categorized by incorrect results returned in less than 10 minutes, 10 minutes or more, and timeouts.}
\label{fig:failures}
\end{figure}

\textbf{Time Savings on Long-Running Tasks.}
Fig.~\ref{fig:tasklength} shows that \method achieves greater time savings as task duration increases. For tasks taking over 60 minutes, \method reduces average completion time from 98 to 47 minutes in cloud-led execution and from 87 to 47 minutes in local-led execution. For tasks taking less than 10 minutes, the difference is within one minute in both modes.

\textbf{Reduction in Task Failures.}
Fig.~\ref{fig:failures} shows that \method reduces different types of failures in the two execution modes. In cloud-led execution, \method reduces timeouts from 52 to one, despite an increase in incorrect results from 30 to 48. In local-led execution, \method reduces the number of incorrect results from 68 to 55 and the number of timeouts from 10 to zero.

\textbf{Synchronization Overhead.}
\method-HCL sends approximately seven times as many input tokens to the cloud model as HCL. However, 93\% of these tokens are served from the provider's cache, and cloud inference accounts for only 4.6\% of the average task completion time. At the edge, state generation requires no additional inference rounds and accounts for only 0.8\% of output tokens.

%% file: sections/relatedwork.tex
\subsection{Cloud-Edge Agent Systems}

Agent systems can be deployed in the cloud, at the edge, or across both environments. For cloud-based agent systems, existing studies focus on improving execution efficiency through workflow orchestration~\cite{Murakkab}, inference scheduling~\cite{Agentix}, and parallel execution of LLM inference and tool calls~\cite{PASTE}. For edge-based agent systems, research efforts primarily focus on reducing computational overhead and execution latency under resource constraints~\cite{SparseLoom}. For example, ShowUI~\cite{ShowUI} employs a lightweight vision-language-action model for GUI interaction, while MobileExplorer~\cite{MobileExplorer} overlaps model inference with UI exploration to accelerate local execution.

To leverage the complementary capabilities of cloud and edge models, recent studies have explored cloud--edge collaboration through model routing and agent coordination. HybridFlow~\cite{HybridFlow} dynamically assigns subtasks to cloud or edge models, while Hera~\cite{Hera} and EdgeWise~\cite{EdgeWise} select models at each execution step. AdecPilot~\cite{AdecPilot} delegates detailed planning and failure recovery to edge agents. EcoAgent~\cite{EcoAgent} combines cloud planning with local execution and verification. PEVR and EVA~\cite{HybridMAS} employ periodic cloud supervision, while PAAC~\cite{PAAC} sanitizes execution feedback to protect sensitive local data. However, existing studies pay limited attention to what information should be synchronized between cloud and edge agents and when synchronization should occur. Consequently, agents may make decisions based on incomplete or outdated information, leading to repeated execution failures, prolonged task execution, and lower task success rates.

\subsection{Multi-Agent Systems}
Existing studies on multi-agent systems have explored how agents with different roles and capabilities can collaborate to solve complex tasks. AutoGen~\cite{AutoGen} facilitates agent collaboration through customizable conversation patterns, while MetaGPT~\cite{MetaGPT} employs standard operating procedures to coordinate specialized agents. Recent studies have also investigated information management to improve agent coordination. DCA~\cite{DCA} dynamically allocates shared task information to individual agents, while SagaLLM~\cite{SagaLLM} integrates persistent memory, operation validation, and compensating transactions to maintain execution consistency and support failure recovery. However, these approaches overlook the heterogeneity of cloud and edge environments, limiting effective coordination between cloud and edge agents.

%% file: sections/conclusion.tex
In this paper, we propose \method, a state synchronization layer for cloud--edge agent systems. \method combines state representation, event-driven execution control, and incremental state synchronization to provide cloud and edge agents with up-to-date information for decision-making. Our evaluation demonstrates that \method achieves the highest task success rates in both cloud-led and local-led execution modes while substantially reducing average task completion time.

%% file: sections/authorsbiography.tex
\begin{IEEEbiography}[{\includegraphics[width=1in,height=1.25in,keepaspectratio]{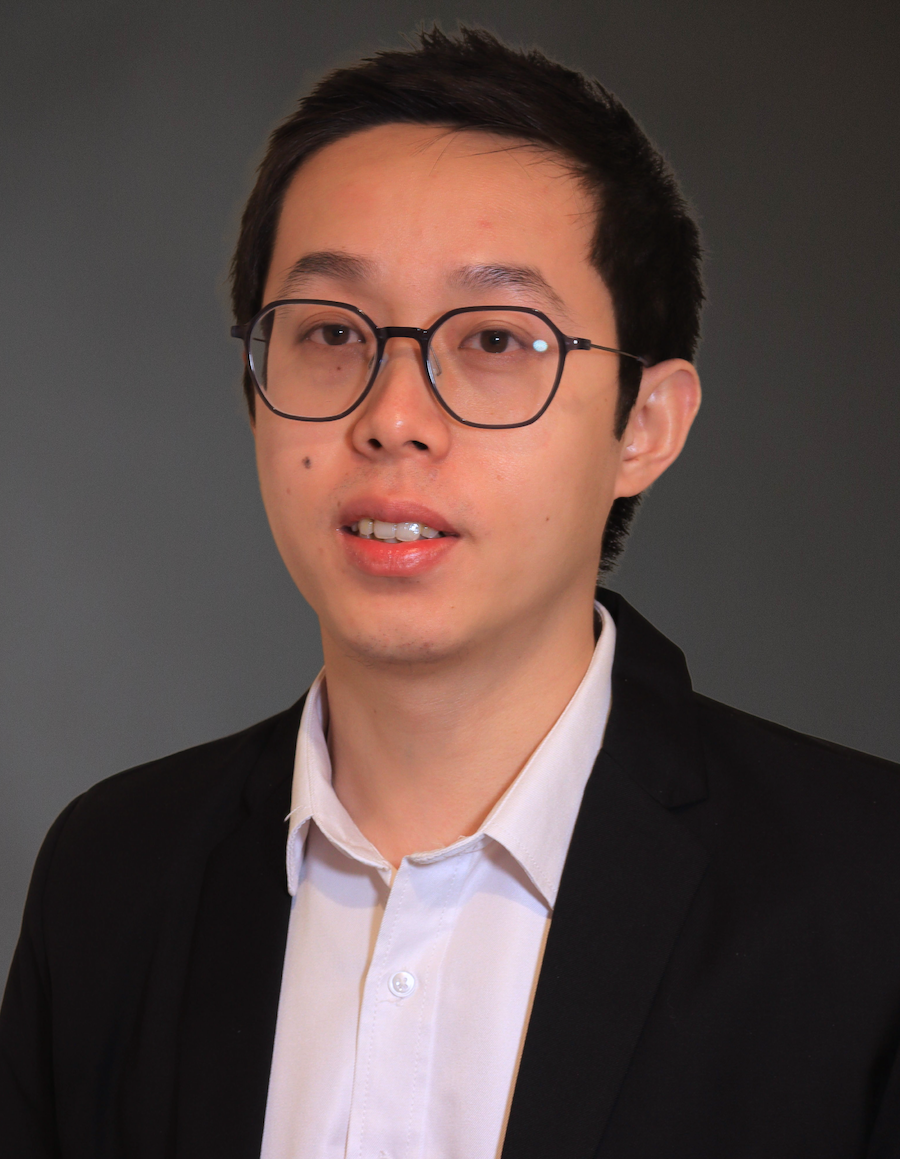}}]{Di Wu} is currently a Lecturer with the College of Information Engineering, Zhejiang University of Technology, Hangzhou, China. He received his Ph.D. degree in Computer Science from the University of St Andrews, UK, in 2024. Prior to joining Zhejiang University of Technology, he was a Research Fellow at the University of St Andrews, where he was involved in the UKRI National Edge AI Hub. His research interests include edge intelligence, federated learning, distributed machine learning, and the Internet of Things.
\end{IEEEbiography}
\vskip -2.5\baselineskip plus -1fil

\begin{IEEEbiography}[{\includegraphics[width=1in,height=1.25in,keepaspectratio]{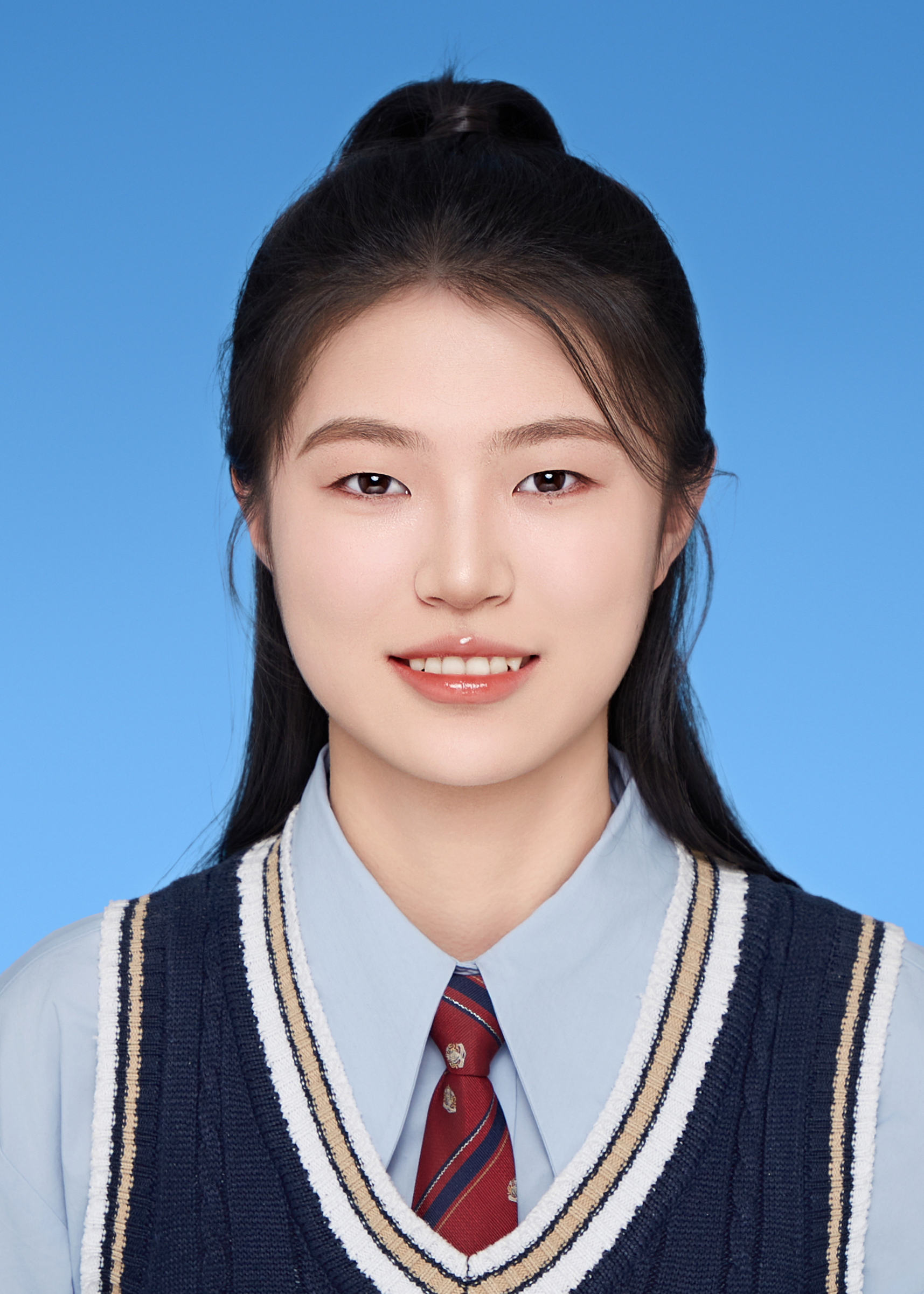}}]{Yining Jia} is an undergraduate student majoring in Data Science and Big Data Technology at Zhejiang University of Technology. Her research interests include machine learning, data mining, edge computing, and AI agents.
\end{IEEEbiography}
\vskip -2.5\baselineskip plus -1fil

\begin{IEEEbiography}[{\includegraphics[width=1in,height=1.25in,keepaspectratio]{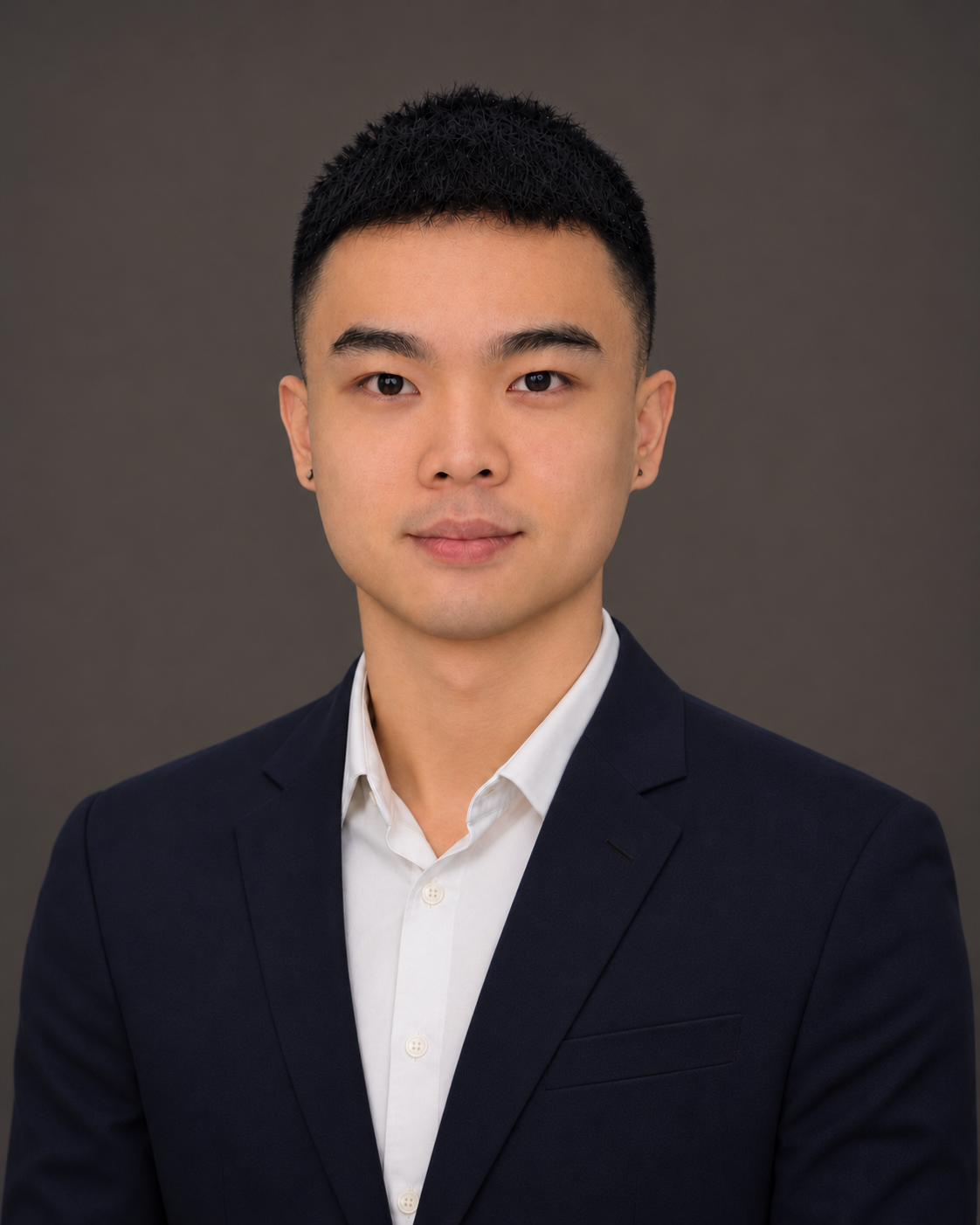}}]{Jiawei Luo} is currently pursuing a Ph.D. degree in computer science at the University of St Andrews, U.K. He received M.S. degree in Embedded Systems from the University of Southampton, U.K., in 2020. His research interests lie in edge computing and machine learning system.
\end{IEEEbiography}
\vskip -2.5\baselineskip plus -1fil

\begin{IEEEbiography}[{\includegraphics[width=1in,height=1.25in,keepaspectratio]{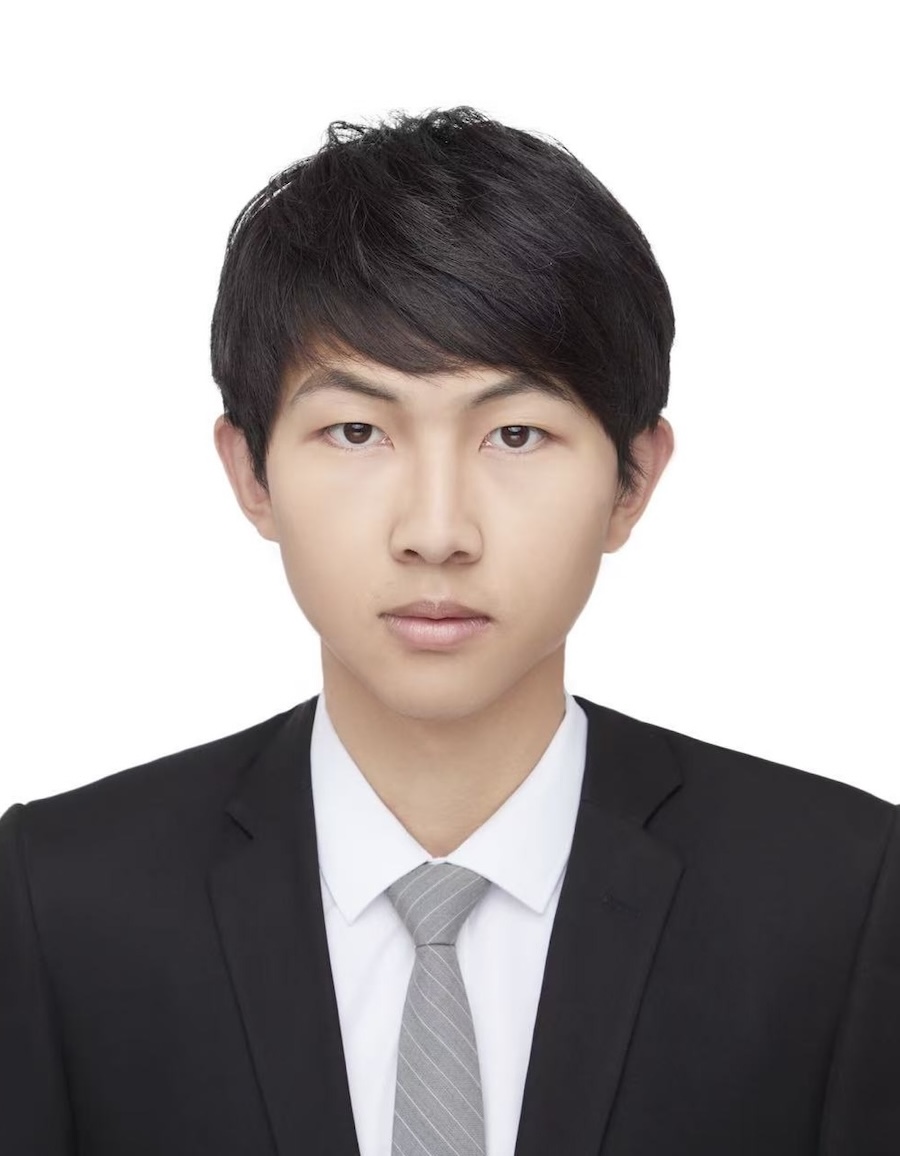}}]{Yizhou Han} is a PhD Student at the University of St Andrews. He received his MSc degree in Computer Science from the University of St Andrews, UK. His research interests include federated learning, AI inference, edge computing, and the Internet of Things (IoT). 
\end{IEEEbiography}
\vskip -2.5\baselineskip plus -1fil

\begin{IEEEbiography}[{\includegraphics[width=1in,height=1.25in,keepaspectratio]{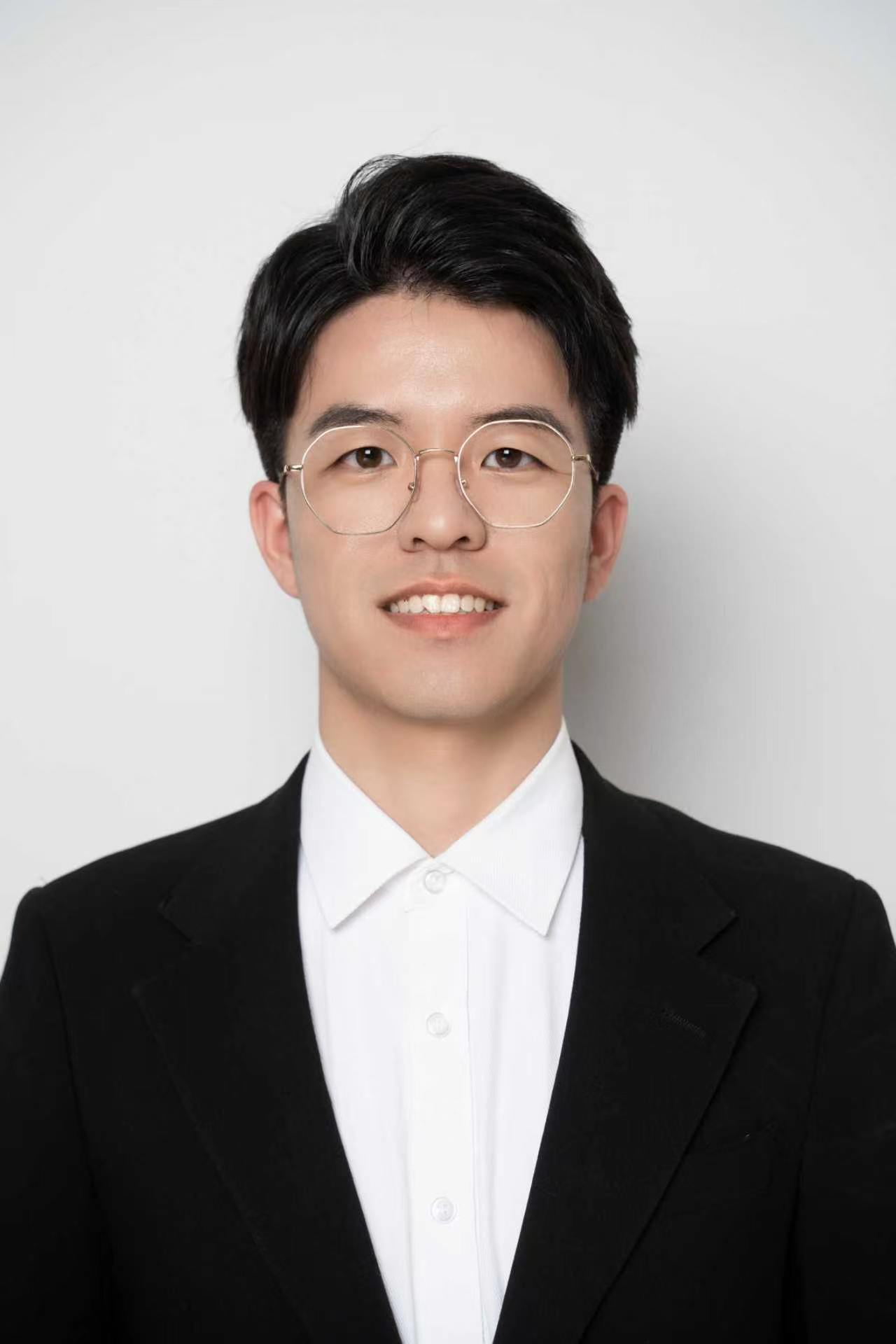}}]{Yijun Shen} 
Yijun Shen received the B.S. degree in the Department of Automation and Electrical Engineering from Zhejiang University of Science and Technology, Hangzhou, China, in 2018. He received the Ph.D. degree in control science and engineering from Zhejiang University of Technology, Hangzhou, China, in August 2025. He is currently a Postdoctoral Researcher at Zhejiang University of Technology, Hangzhou, China. His research interests include artificial intelligence, transfer learning and information fusion.
\end{IEEEbiography}
\vskip -2.5\baselineskip plus -1fil

\begin{IEEEbiography}[{\includegraphics[width=1in,height=1.25in,keepaspectratio]{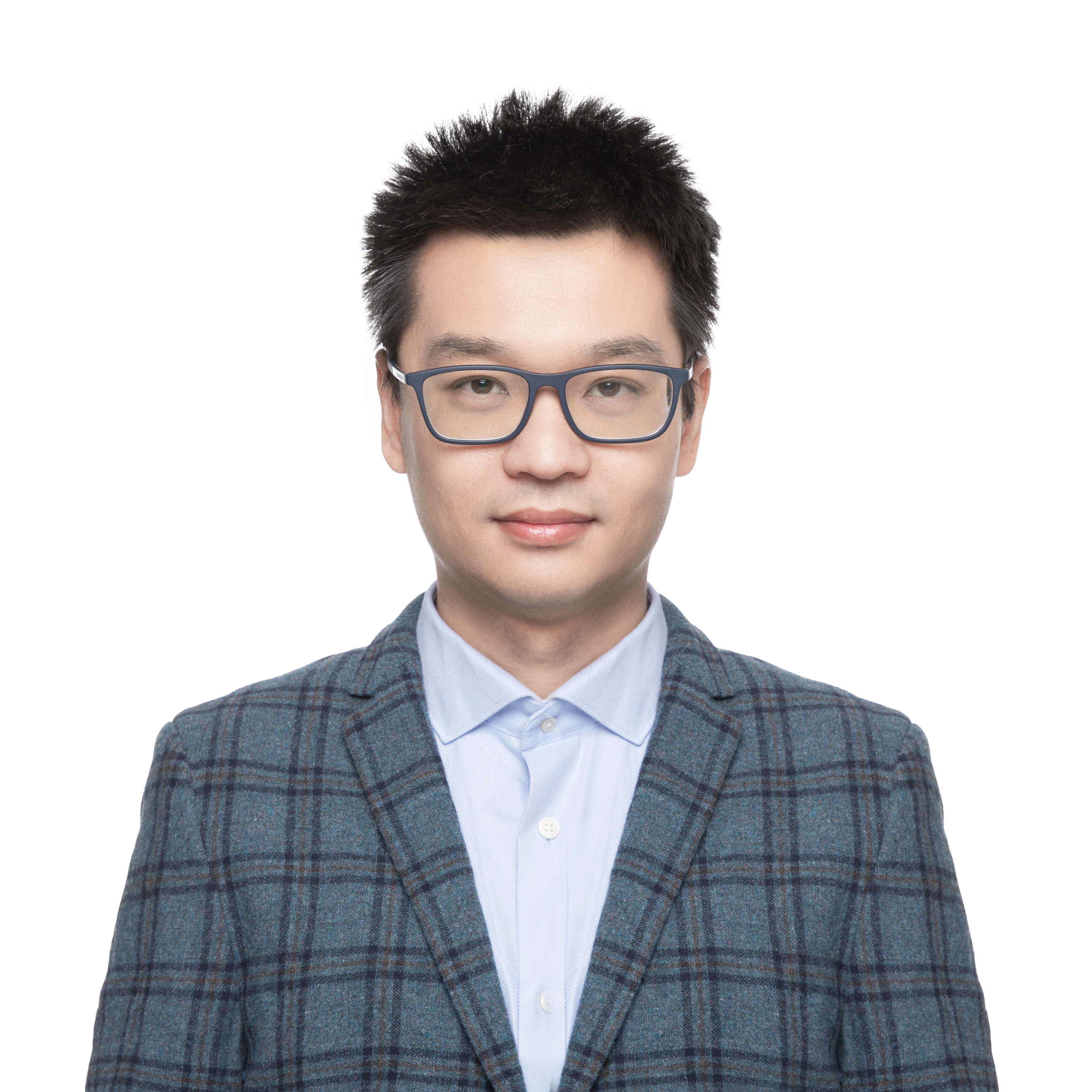}}]{Zheming Wang} 
Zheming Wang (Senior Member, IEEE) received the B.S. degree in mechanical engineering \& automation (mechatronics) from the School of Mechanical engineering of Shanghai Jiao Tong University, Shanghai, China, in 2012 and the Ph.D. degree in control and mechatronics from the Department of Mechanical Engineering, National University of Singapore, Singapore, in 2016. He is currently a Professor with the Department of Automation, Zhejiang University of Technology, Hangzhou, China. His main research interests include model predictive control, set-theoretic methods, and data-driven control.
Dr. Wang is an Associate Editor for the IEEE CSS Conference Editorial Board, the IEEE CSS Technology Conference Editorial Board, IEEE Transactions on Automatic Control, IEEE Control Systems Letters and the IFAC/Elsevier journal Nonlinear Analysis: Hybrid Systems.
\end{IEEEbiography}
\vskip -2.5\baselineskip plus -1fil

\begin{IEEEbiography}[{\includegraphics[width=1in,height=1.25in,keepaspectratio]{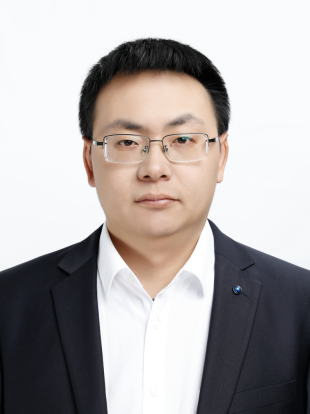}}]{Bo Chen} 
received the B.S. degree in information and computing science from Jiangxi University of Science and Technology, Ganzhou, China, in 2008, and the Ph.D. degree in Control Theory and Control Engineering from Zhejiang University of Technology, Hangzhou, China, in 2014.
He joined the Department of Automation at Zhejiang University of Technology in 2018, where he is currently a Professor. He was a Research Fellow with the School of Electrical and Electronic Engineering, Nanyang Technological University, Singapore, from 2014 to 2015 and from 2017 to 2018. He was also a Postdoctoral Research Fellow with the Department of Mathematics, City University of Hong Kong, Hong Kong, from 2015 to 2017. His current research interests include information fusion, distributed estimation and control, networked fusion systems, and secure estimation of cyber-physical systems.
Prof. Chen received the Outstanding Thesis Award of the Chinese Association of Automation in 2015, the First Prize of Natural Science of the Ministry of Education in 2020, and the First Prize of Natural Science of Zhejiang Province in 2024. He serves as an Associate Editor for IET Control Theory and Applications, Journal of the Franklin Institute, and Frontiers in Control Engineering, and as a Guest Editor for IEEE Transactions on Industrial Cyber-Physical Systems.
\end{IEEEbiography}
\vskip -2.5\baselineskip plus -1fil

%% file: sections/appendix.tex
\clearpage
\appendices

\onecolumn
\section{Predefined State Collection}
\label{app:predefined_states}

Appendix~\ref{app:predefined_states} provides a detailed description of the predefined state fields, the information collected, and when each field is collected.

\begin{table*}[ht]
    \centering
    \caption{Predefined State Fields and Collection Timing in \method.}
    \label{tab:predefined_states}
    \small
    \renewcommand{\arraystretch}{1.2}
    \setlength{\tabcolsep}{5pt}
    \begin{tabular}{
        @{}
        p{0.19\textwidth}
        p{0.48\textwidth}
        p{0.27\textwidth}
        @{}
    }
    \toprule
    \textbf{State Field} &
    \textbf{Collected Information} &
    \textbf{Collection Timing} \\
    \midrule

    \multicolumn{3}{@{}l}{
        \textbf{System and Environment Configuration}
    } \\
    \midrule

    MCP capabilities
    & Node identifiers, node descriptions, and configured tool names.
    & Task initialization. \\

    Edge model configuration
    & Model identifier, reasoning settings, context window size,
    maximum output tokens, and supported input modalities.
    & Task initialization. \\

    Task environment
    & Container images, network settings, working directories,
    and configuration changes.
    & Task initialization and subtask start. \\

    Container configuration
    & Image identifiers, network modes, runtime users,
    filesystem permissions, mounts, CPU quotas, memory limits,
    and GPU allocations.
    & Task initialization and subtask completion. \\

    \midrule
    \multicolumn{3}{@{}l}{
        \textbf{Software Dependencies}
    } \\
    \midrule

    System packages
    & Package managers, installed packages, package versions,
    and package additions or removals.
    & Task initialization and subtask completion following
    shell execution or package metadata changes. \\

    Python packages
    & Interpreter paths, Python versions, package metadata
    directories, installed packages, and version changes.
    & Same triggers as system packages. \\

    Build-time dependencies
    & Dockerfile names, declared installation commands,
    and associated package arguments.
    & Task initialization. \\

    \midrule
    \multicolumn{3}{@{}l}{
        \textbf{Task and Tool Execution}
    } \\
    \midrule

    Tool execution
    & Tool names, invocation identifiers, target nodes,
    paths, start times, return status, and retry indicators.
    & Tool invocation, tool return, and subtask completion. \\

    Tool failures
    & Error messages, repeated failure counts,
    and references to subsequent successful retries.
    & Tool failure and successful retry. \\

    Execution artifacts
    & Output paths, file existence, size, modification time,
    permissions, file types, and verification evidence.
    & File creation, modification, artifact reporting,
    and subtask completion. \\

    Subtask execution
    & Execution status, duration, exceptions, tool invocation
    statistics, message counts, reasoning rounds, and token usage.
    & Subtask start and completion. \\

    \midrule
    \multicolumn{3}{@{}l}{
        \textbf{Runtime Monitoring and Collaboration}
    } \\
    \midrule

    Memory failures
    & Container out-of-memory (OOM) status, OOM events,
    and changes in OOM kill counts.
    & Container snapshot comparison. \\

    Inference failures and recovery
    & Termination reasons, context window overflow, error counts,
    consecutive failures, retry outcomes, and recovery status.
    & Model runtime events and subtask completion. \\

    Inference service and KV cache
    & Active and queued requests, service status,
    and KV cache allocation failures.
    & Subtask start, initial inference failure,
    and context-related errors. \\

    Connectivity and execution failures
    & MCP connection failures, RPC errors, process exits,
    subtask timeouts, and intervention triggers.
    & Corresponding runtime or intervention events. \\

    \bottomrule
    \end{tabular}
\end{table*}

\twocolumn

\onecolumn
\section{Execution Exception Handling}
\label{app:execution_exceptions}

Table~\ref{tab:execution_exceptions} summarizes the execution exceptions monitored by \method, the corresponding trigger conditions, and the intervention mechanisms in HCL and HLL modes.

\begin{table*}[ht]
    \centering
    \caption{Execution Exception Conditions and Intervention
    Mechanisms in \method.}
    \label{tab:execution_exceptions}
    \small
    \renewcommand{\arraystretch}{1.2}
    \setlength{\tabcolsep}{5pt}
    \begin{tabular}{
        @{}
        p{0.18\textwidth}
        p{0.38\textwidth}
        p{0.38\textwidth}
        @{}
    }
    \toprule
    \textbf{Exception Type} &
    \textbf{HCL with \method} &
    \textbf{HLL with \method} \\
    \midrule

    \multicolumn{3}{@{}l}{
        \textbf{Execution Limits}
    } \\
    \midrule

    Execution timeout
& Return control to the cloud agent when the subtask deadline is reached. The time limit is set to 15 minutes.
& Request a progress review when the execution time threshold is reached at a tool-call round boundary. The threshold is set to 15 minutes. \\

    Output length limit
    & Return control after three truncated model outputs
    within a subtask if the edge agent has not submitted
    a subtask report.
    & Trigger a mandatory cloud review when a single
    model output reaches the length limit. \\

    \midrule
    \multicolumn{3}{@{}l}{
        \textbf{Execution Failures}
    } \\
    \midrule

    Consecutive tool failures
    & Return control when all tool calls fail in three
    consecutive batches and no changes are detected
    in the monitored files.
    & Trigger a cloud review under the same conditions. \\

    Recurring errors
    & Return control when the same error occurs on the
    same node, tool, and path in at least three of the
    last five batches, provided that comparable file
    snapshots show no changes.
    & Trigger a cloud review under the same conditions. \\

    Verification failure
    & Allow the edge agent to include verification
    results in the subtask report.
    & 	Trigger a mandatory cloud review when a local check fails or the edge agent reports a failed check.\\

    \midrule
    \multicolumn{3}{@{}l}{
        \textbf{Inference Failures}
    } \\
    \midrule

    Inference failure or exhausted recovery attempts
    & Return control to the cloud agent when local
    context recovery attempts are exhausted and
    initiate task finalization if applicable.
    & Request cloud intervention upon an inference
    service failure, the first context overflow, or
    exhaustion of context recovery attempts.
    Intermediate context compression and reconstruction
    are handled locally. \\

    \bottomrule
    \end{tabular}
\end{table*}
\twocolumn